\documentclass[aps,prmat,reprint,groupedaddress]{revtex4-2}

\usepackage{color}
\usepackage{lineno}
\usepackage{graphicx}
\usepackage[english]{babel}
\begin{document}

\preprint{}

\title{Microstructure polarization and the origin of the Bauschinger effect: insights from dislocation dynamics}

\author{S. Queyreau\textsuperscript{1}} \email{sylvain.queyreau@cnrs.fr}
\affiliation{\textsuperscript{1} Université Sorbonne Paris Nord, LSPM-CNRS, UPR 3407, 93430 Villetaneuse, France} 

\author{B. Devincre\textsuperscript{2}} \email{benoit.devincre@cnrs.fr}

\affiliation{\textsuperscript{2} Université Paris-Saclay, LEM, CNRS - ONERA, F-92322 Ch\^atillon, France}

\begin{abstract}
{Most materials exhibit a hysteresis loop in their stress–strain response when loaded in alternating directions. This phenomenon, known as the Bauschinger effect, is linked to reversible plastic deformation and governs damage accumulation and, ultimately, failure. Here, we use mesoscale dislocation dynamics simulations of fcc metals to identify two previously unreported dislocation mechanisms underlying the tension–compression asymmetry. We first show that no long-range internal stress can be measured in the simulations, which rules out a back-stress origin. Analysis of the dislocation network then reveals that the microstructure is polarized: it can be decomposed into locally convex subloops whose curvature is set by the applied stress. This polarization gives rise to two mechanisms: (i) an asymmetry in the stability of junctions formed by segments whose curvature is set by the applied stress, and (ii) the easy recovery of a significant fraction of stored dislocation segments during backward motion, as subloops progressively change polarization. We further show that the irreversible part of the plastic deformation, which ends the hysteretic behaviour, is associated with collinear annihilation, the only mechanism that opens the microstructure to unexplored regions of the crystal. These results provide a basis for predictive macroscale models of cyclic deformation. They also offer mechanistic insight for interpreting experiments and for designing structural components with longer life under cyclic loading.}\end{abstract}

\maketitle

\section{Introduction}

The history of the past imposed deformations dramatically affects the mechanical response of materials. This can be seen at the macroscale by a hysteresis behavior developing on the deformation curves when alternating the loading direction \cite{Bauschinger:1886, Brown:1971, Argon:2008}. The onset of plastic flow is typically well rounded on a transient, and the flow stress is often reduced compared to the end of the previous deformation stage. This tension-compression asymmetry - also known as the Bauschinger effect (BE) - exists in a multitude of crystalline materials ranging from pure and alloyed systems \cite{Brown:1971} to single \cite{Buckley:1956, Pedersen:1981,Levine:2019} and poly-crystals \cite{Buckley:1956}. Since the materials can undergo much more cumulative deformation at reduced stress levels under alternating deformation than in monotonous deformation modes, part of the plastic deformation appears to be reversible. Understanding the origins of the tension-compression asymmetry and the associated reversibility thus becomes crucial for understanding cyclic deformations and predicting the lifetime of materials for various current applications ranging from microelectronic devices to biocompatible implants and large structural frames of buildings \cite{Kubin:2013fk}. The tension-compression asymmetry is therefore associated with crucial technological, economic and safety issues. The modeling of the BE and cyclic behavior is a long-standing problem and a physics-based model with real predictive capability has yet to be formulated.

Dislocation dynamics and their interactions among themselves or with other crystalline defects control the plastic behaviour of the crystalline materials and lead to the formation of organised microstructures. Among the various strengthening mechanisms, dislocation-dislocation interactions play a central role as they represent the totality of the strain hardening in pure systems, and will always remain operative even in the presence of other strengthening mechanisms. Somewhat counter-intuitively, tension-compression asymmetry is arguably the most confusing in the case of single crystals. Few experimental investigations on FCC single crystals have been attempted~\cite{Buckley:1956,Wadsworth:1963,Marukawa:1971, Yakou:1985,Pedersen:1981,Hasegawa:1982, Hsu:1984,Nasu:1984,Ebener:1991, Levine:2019}, the BE is noticeable even after very small prestrain, and  increases significantly with the amount of deformation. Most studies focus on single  \cite{Buckley:1956, Wadsworth:1963, Marukawa:1971,Hsu:1984,Yakou:1985} or double slip loading directions \cite{Buckley:1956,Wadsworth:1963,Marukawa:1971,Pedersen:1981}, but little is known about the high symmetry directions such as [001] or [111] \cite{Yakou:1985, Levine:2019}. The latter are stable multislip conditions that are essential to understanding the loading conditions found in grains of polycrystals. Besides, for seemingly identical conditions, the intensity of the observed BE may differ by half an order of magnitude from study to study, which demonstrates a very strong impact of experimental conditions and initial microstructures (which is not uncommon for single-crystal studies). The spreading of results found for BE experiments contrasts with the very reproducible  behavior observed in single-crystals deformed cyclically \cite{Cheng:1981, Mughrabi:1978,Lepisto:1986,Bretschneider:1997, Gong:1997,Li:2009, Li:2011}. The saturation stress, in particular, observed under a large number of alternating deformation cycles is rather well defined for a given material and several independent groups have obtained consistent results in studies separated by several decades \cite{Li:2011}. The saturation stress appears thus to be entirely controlled by the statistical average of elementary mechanisms, rather than by more classical impacting parameters of the plastic behaviour such as initial microstructure and initial dislocation densities, or crystal purity.

Two main explanations of BE have been proposed in the literature. The first one is associated with the partial dissolution during reverse deformation of the microstructures formed during the first deformation stage \cite{Buckley:1956, Sleeswyk:1978, Depres:2008fk, Rauch:2011kx}. However, in the case of single-crystals of pure metals, there is neither  clear elementary dislocation mechanism to substantiate this proposition, nor  direct evidence of what happens within the dislocation microstructure from, for instance, in-situ observations in a TEM. What is more, a convincing explanation should be able to clearly justify the origins of the transient regime and the reversibility observed and provide quantitative values. At the small scale, the motion of dislocation is not continuous but operates though intermittent strain bursts akin to avalanche phenomena \cite{Miguel:2006ly, Dimiduk:2006, Csikor:2007lr, Devincre:2008lr}. And these aspects have never been discussed in the context of the BE.

The second major explanation of the BE is found in the so-called composite model \cite{Asaro:1975eu, Mughrabi:88, Argon:2008}. According to this model, the deformation microstructures are interpreted into a hard phase (walls made of large quantities of immobile dislocations) and a soft phase (cell interiors with a lower density of mostly mobile dislocations). Dislocations accumulate on each side of the walls depending on their sign. In turn, the microstructure becomes polarized leading to resistive Long Range Internal Stresses (LRIS) or backstresses, which may assist dislocations during their reverse motion. While, there is no doubt that dislocation patterns can be found during cyclic deformation or in a Bauschinger experiments at large deformation, this is much less clear in the case of small to intermediate strains, for which patterns are not yet fully formed. For this deformation range, patterns have never been really observed in mesoscale simulations, and actual patterns may well be very different from the simplified picture of the composite model, which thus cannot constitute the BE explanation. Finally, no LRIS was found in recent Xray micro diffraction experiments at intermediate deformation \cite{Kassner:2009fk, Kassner:2013fk}.

{In this work, we investigated the BE and cyclic deformation of single crystals of FCC Cu and Ni metals using mesoscale simulations. Such simple systems constitute well defined and universal configurations. The associated dislocation-dislocation interactions control the plastic flow in pure systems and polycrystals with large grain sizes, and will still be present when other mechanisms are present \cite{Kubin:2013fk, queyreau:2010}. To meet this goal, we employ Discrete Dislocation Dynamics (DDD) simulations presented in \S\ref{sec:Metho}, which is to date one of the few techniques that can relate directly realistic 3D microstructures of dislocations to the mechanical state in the crystal and the flow stress. We carried simulations of Bauschinger experiments covering a comprehensive set of conditions in terms of prestrain and loading directions (\S\ref{sec:DDDsim}). We then show that the strong BE obtained cannot be explained by polarized LRIS that are absent from our simulations (\S\ref{sec:NoLRstress}). We then propose statistical analyses of the DDD simulations to unravel the topological polarization of the dislocation microstructure. This microstructure polarization driven by the applied stress is the explanation of the two dislocation elementary mechanisms that explain the BE (\S\ref{sec:Identif}). A crystal plasticity model incorporating these mechanisms was proposed in an early preprint of this work \cite{queyreau:2021b}, and an updated formulation will be presented in a separate paper.}

\section{Methodology}
\label{sec:Metho}

We simulate plastic deformation at the mesoscale using Discrete Dislocation Dynamics (DDD) simulations. We employ the microMegas DDD code \cite{Devincre:2011fk} whose parallel implementation allows for large-scale simulations with few $10^5$ segments to reproduce realistic dislocation microstructures in a large crystal volume. Dislocation lines are topologically modelled in the code with chains of interconnected segments whose orientation and length are defined on a simulation lattice that is homothetic to the real crystal lattice. The use of periodic boundary conditions allows the balancing of the net flux of dislocations across simulation boundaries and allows the use of analytical closed-form solutions for the dislocation stress field solutions of the mechanical problem in an infinite elastic isotropic media \cite{HiLo:92}. Dislocation motion is a reaction to a glide force $\mathbf{F}_g$ calculated from various contributions. i) The applied stress field drives plastic deformation; ii) the stress field of all other dislocation segments, which leads to dislocation-dislocation long-range interactions; iii) a selfstress contribution, which is a reaction force accounting for the energy variation induced by the change of curvature and length of the segment.

\begin{table}[!ht]
\caption{Material properties used in the DDD simulations. Temperature T=300K}
\label{tab:paramDDD}
\begin{ruledtabular}
\begin{center}
\begin{tabular}{ c c c c c c  } 
 \textbf{Material} & $\mathbf{\mu}$ (GPa) & $\mathbf{\nu}$ & $\mathbf{b}$ (nm) & $\mathbf{B}$ (Pa.s$^{-1}$) & $\mathbf{\tau_{III}}$ (MPa) \\
 \hline
 Ni & 94.7 & 0.276 & 0.249 & 5.5 10$^{-5}$ & 67.6 \\
 Cu & 42 & 0.431 & 0.256 & 5.5 10$^{-5}$ & 30 \\
\end{tabular}
\end{center}
\end{ruledtabular}
\end{table}

Simulations of dislocation dynamics also involve mobility laws that relate the force $\mathbf{F}_g$ on the dislocation segments to their velocity $v$, which can be determined through atomistic simulations \cite{Domain:2005, Gilbert:2011, Queyreau:2011}. In FCC metals at temperatures T close to room temperature, dislocation mobility is mainly controlled by a small lattice friction force ($\mathbf{F}_f$) and phonon drag. Hence, the segment velocity law used in the present study takes the simple form, $v = ( \left| \mathbf{F}_g - \mathbf{F}_f \right|   b^2 l  ) /B  ( T  )$ where B(T) is an isotropic damping coefficient, $l$ is the segment length and $b$ the Burgers vector magnitude ($c.f.$ Table \ref{tab:paramDDD}). As the effective mass of dislocations is extremely low, inertia effects can be neglected and segment dynamics are solved with a finite difference algorithm. The updating of segment positions at each simulation time step is the occasion to detect potential collisions between dislocation lines that may be associated with reactions like junction formations or dislocation annihilations. In addition, DDD simulations also account for the dislocation cross-slip phenomena, i.e., the ability of some dislocations with lines parallel to their Burgers vector to change their slip plane. This mechanism is a thermally activated process, which is accounted for in the simulation code through a Monte Carlo algorithm. With this approach, we assume that the probability of a cross-slip event follows an Arrhenius equation. The cross-slip activation energy $\Delta G_{CS}$ is evaluated for Ni and Cu following a procedure first defined in \cite{kubin92} and involving a critical stress amplitude $\tau_{III}$ ($c.f.$ Table \ref{tab:paramDDD}). {Since cross-slip contributions to dislocation dynamics are found to weakly affect the conclusions of this study, details regarding cross-slip calibration are not recalled and can be found elsewhere \cite{kubin92} }. Typical outputs of DDD simulations are the flow stress $(\tau)$ required to deform the simulated volume at a given strain rate, the evolution of dislocation density $(\rho)$ and the shear stain distribution on slip systems that are provided in correlation with the three-dimensional arrangement of the dislocation network.

Great care has been paid to the set-up of simulations. Since dislocation patterns and mean free path are known to be proportional to the mean spacing between dislocations \cite{Kocks:03, Zaiser:2014fk} $\lambda  \approx 1 / \sqrt{\rho}$, the dislocation discretization length and the linear dimensions of the simulated volumes have been systematically scaled with respect to $\lambda$. In all the reported simulations, the dislocation line discretization length and the simulated volume equal to $\lambda / 5$ and $(13 \times 14.4 \times 17.2 \times \lambda^3)$, respectively. Such scaling laws give for instance a simulated volume equal to $6.5 \times 7.2 \times 8.6 \: \mu\mathrm{m}^3$  for simulations with a dislocation density about $4 \; 10^{-2} \; \mathrm{m}^{-2}$ at $1 \%$ strain. Deformation is performed under a constant strain rate control that corresponds to an average velocity lower than $1 \; \mathrm{ms}^{-1}$ of mobile dislocations. This corresponds for instance to an imposed strain rate of $20 \; \mathrm{s}^{-1}$ in the simulated volume defined above.

\section{DDD simulations of the Bauschinger test}
\label{sec:DDDsim}

First, we present large scale DDD simulations of the Bauschinger test, and demonstrate that they capture most of the qualitative features and quantitative values of the BE observed experimentally. We performed a comprehensive study of the tension-compression asymmetry as a function of prestrain and single-crystal orientation, which were identified as key parameters of the BE. 

One single evaluation of the BE requires a set of three different successful large scale simulations. i) A first simulation for the prestrain, chosen in tension, is performed to build the forward dislocation microstructure. For deformation directions corresponding to stable multislip conditions, plastic activity is expected to be evenly distributed over the possible slip systems during prestrain. However, due to the micrometric dimensions of the simulation boxes and the intermittent nature of the dislocation movement, the plastic activity may not be the same on the different slip systems. This is why several initial microstructures consisting of prismatic loops have been considered for all orientations, ranging from a number of 5 to 10 (the [111] orientation proved to be the most unstable). The 'best' prestrain simulations were then selected as those associated with the most evenly distributed plastic activity over the possible slip systems. Under those conditions, the simulations reproduced the  hardening and dislocation storage rates expected from experiments for the orientation considered. The final microstructure at the end of the prestrain was then carefully relaxed to avoid missing any microplastic effects or artificially destroying/promoting metastable dislocation configurations. Two additional simulations were performed starting from that relaxed microstructure (i.e. applied stress $\sigma_{app} = 0 $). ii) A second simulation was performed in compression (or \emph{backward} direction) to observe the BE and iii) a third simulation was performed in continued tension (or \emph{forward} direction). This last curve, starting from the same accumulated strain and relaxed microstructure as ii), thus constitutes a clear reference to observe and to quantify the BE. Overall, the present manuscript covers about 20 successful large scale simulations (and required an additional 15 different unreported prestrain simulations), they were carried over a wide range of configurations with various amounts of prestrain $\gamma_{pre}$ and loading directions corresponding to single slip: [135] (with $\gamma_{pre}$ = 1 \%), and to stable multislip conditions: [112] (with $\gamma_{pre}$ = 0.25; 1 \%), [111]  ($\gamma_{pre}$ = 1 \%) and [001] ($\gamma_{pre}$ = 0.25; 0.5; 0.75; 1; 8 \%).

\begin{figure*}[htbp]
\includegraphics[width = 0.24\linewidth]{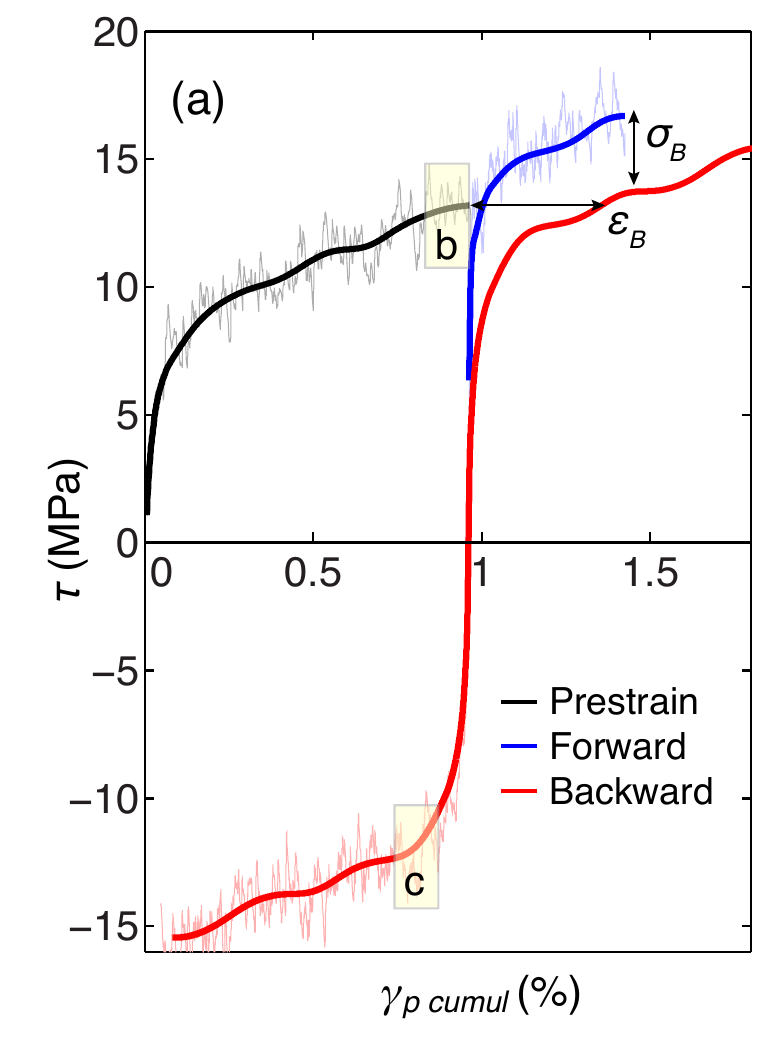}
\includegraphics[width = 0.71\linewidth]{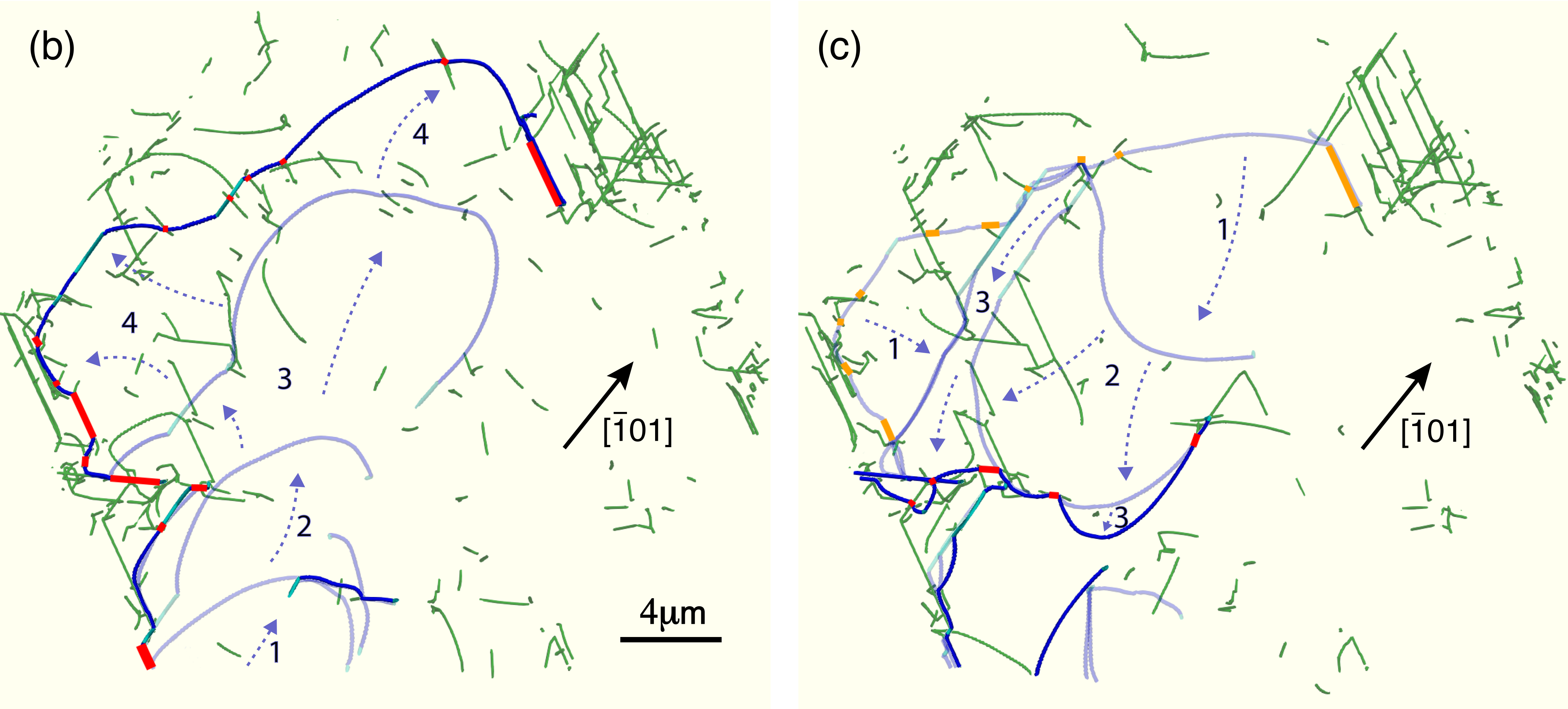}
\caption{Examples of hysteresis curve and dislocation microstructures obtained during a DDD simulation of a Bauschinger test of a Ni $[001]$ single crystal. (a) Hysteresis behavior obtained in the flow stress as a function of cumulated plastic deformation. A first predeformation is applied in tension (in black) and then is followed by either a deformation in compression (in red) or in continued tension (in blue). Thick lines correspond to the average behavior calculated from a Gauss kernel smoothing procedure. Two typical BE parameters are also defined in the curve as the Bauschinger stress $\sigma_{BE}$ and strain $\epsilon_{BE}$. (b) A plastic avalanche is triggered by the destruction -unzipping- of a junction at the end of the prestrain ($0.8-1\%$). This sequence corresponds to periodic snapshots of the dislocation microstructure contained in a slice of the simulated domain ($0.1\;\mu \mathrm{m}$ thick) and corresponding to the mobile dislocation systems (in blue). These segments may react and lead to binary junctions (thick red lines) with other ‘forest’ systems (in green). (c) This second sequence corresponds to the same region as in (b) observed at the beginning of compression ($1 - 0.8\%$). The destruction of weak junctions allow remobilizing long segments of primary dislocations, and is associated with the subsequent destruction of many other junctions (in orange). The mobile segments mostly revisit regions that have been explored during prestrain. {See movies in Supplementary data.} }
\label{fig:1}
\end{figure*}

DDD simulations are concerned with Ni and Cu. The motivation for focusing on these two materials is threefold. First, they constitute model materials for other fcc materials with intermediate values of stacking fault energies leading to dissociation of dislocations into Shockley partials (while not accounted for here). Second, a number of experimental investigations exist in the experimental literature regarding the cyclic deformation of these materials in the case of single crystals. Third, forest hardening associated to dislocation interactions scales with the shear modulus. Ni in particular has a relatively large shear modulus $\mu = 94.7$ GPa, forest hardening can thus be clearly seen on DDD deformation curves and this will allow for an unambiguous evaluation of the BE (in particular the BE stress parameter $\sigma_{BE}$ defined later).

Figure ~\ref{fig:1}(a) displays a typical stress-strain curve obtained in Ni during a Bauschinger test simulation. The loading direction corresponds to [001], which exhibits the largest BE among the chosen directions. Let's focus on the forward tension behavior for now. For this high symmetry axis, at least four non-collinear slip systems are activated simultaneously and are associated with different Burgers vectors. Their interactions may lead to the formation of binary junctions that effectively minimize the overall elastic strain energy but lock mobile dislocations. The plastic flow is thus controlled by the junction destruction and is associated with an initially linear hardening with a slope close to $\mu/150$ in good agreement with experiments \cite{Kubin:2013fk}. Serrations are clearly present on all the simulated deformation curves and these can be attributed to strain bursts and dislocation avalanches. This is confirmed by the simulation sequence in Fig.~\ref{fig:1}(b) extracted at the end of the prestrain, where intermittent dislocation motion is observed. A strain burst typically starts from the destruction of a junction through the lateral motion -unzipping- of the mobile segment connected to the junction under the effect of the external loading \cite{Bulatov:1998}, corresponding to a stress peak on the deformation curves. This first event triggers a cascade of other junctions destruction and strain production leading to a decrease in the stress applied (in a strain rate controlled simulation). Strain bursts stop when the mobile segment becomes pinned again by the collision with the dislocation microstructure and the formation of new junctions. These strain bursts are characterized by the so-called scale-free power law distribution \cite{Csikor:2007lr, Devincre:2008lr}. Fig.~\ref{fig:1}(b) also illustrates the large amount of immobile dislocation segments stored when dislocations become blocked and are typically left at the edge of the area swept by mobile dislocations. This mechanism is at the origin of dislocation density increase and material strengthening.

\begin{table}[!ht]
\caption{{Estimates of the BE intensity observed in DDD simulations for various prestrains and loading orientations. Error values are estimated from the fluctuations observed on the DDD deformation curves. Experimental ${\sigma_{BE}}$ values from the literature on other materials are rescaled for Ni using the ratios of the shear modulii. s.g. stands for single glide}}
\label{tab:BEinDDD}
\begin{ruledtabular}
\begin{center}
\begin{tabular}{ c c c c } 
\textbf{Axis} & $\mathbf{\gamma_{pre}}$ (\%) & $\mathbf{\epsilon_{BE}}$  (\%) & $\mathbf{\sigma_{BE}}$ (MPa) \\
 \hline
  \cite{Wadsworth:1963} & 0.7  & 0.2 & 0.2 \\
 DDD s.g. & 1 & 0.08 $\pm$ 0.05  & 0.4 $\pm$ 1  \\ 

 \cite{Marukawa:1971} & 2.5  & 0.6 & 0.5 \\
  \hline
 DDD $[112]$ & $0.26$ & 0.2 $\pm$ 0.1 & $1.25$ $\pm$ 1 \\ 
 \cite{Wadsworth:1963} & 0.7 & 0.5 & 0.8 \\
 DDD $[112]$ & $1.0$ & 0.3 $\pm$ 0.1 & $2.1$ $\pm$ 1  \\
 \cite{Buckley:1956} & 1.2 & 0.3 & 1.6 \\
 \hline
 DDD $[111]$ & 1.0 & 0.5 $\pm$ 0.1 & 2.8 $\pm$ 1  \\
 \cite{Yakou:1985} & 0.8 & 0.5 & 2 \\
 \hline
  DDD $[001]$ & 0.25 & 0.05 $\pm$ 0.1  & 1.2 $\pm$ 1  \\ 
 DDD $[001]$ & 0.5 & 0.1 $\pm$ 0.1 & 1.6 $\pm$ 1  \\ 
 \cite{Yakou:1985} & 0.6  & 0.5 & 3.2 \\
 DDD $[001]$ & 0.75 & 0.2 $\pm$ 0.1 & 2.3 $\pm$ 1  \\ 
 DDD $[001]$ & 1.0 & 0.4 $\pm$ 0.1  & 3.4 $\pm$ 1  \\ 
 DDD $[001]$ & 8.0 &  & 17.5   \\ 
\end{tabular}
\end{center}
\end{ruledtabular}
\end{table}

When now considering the backward respond in compression of Fig.~\ref{fig:1}(a), a well defined BE can be seen with a lowered elastic limit, a well-rounded appearance of the initial plastic portion and a permanent stress softening. The behavior observed in compression is very different from the continued tension response which is perfectly in line with the prestrain hardening. The difference between the continued tension and backward compression allows to unambiguously quantify the intensity of BE through two parameters commonly used in the experimental literature: a strain shift $\epsilon_{BE} \approx 0.4\%$ and $\sigma_{BE} \approx 3\,\mathrm{MPa}$ (see Fig.~\ref{fig:1}(a)).

The hysteresis found in the deformation curves is not only in qualitative agreement with deformation shapes observed in experiments but also the BE intensity observed in simulations matches relatively well the experimental values. In the simulations, the BE is stronger as prestrain increases, and a hierarchy exists among the loading directions. For a given prestrain, the BE increases in intensity when considering [135], [112], [111] and [001] loading directions. A more detailed comparison covering more experimental configurations will be presented in forthcoming paper, but for now Table \ref{tab:BEinDDD} presents a comparison of $\epsilon_{BE}$ and $\sigma_{BE}$ obtained in our simulations with experimental values obtained for fcc single-crystals deformed in comparable conditions. Keeping in mind that experiments on single crystals are very delicate and can be impacted by many experimental conditions, a relatively nice agreement can be found with our simulations. Next, we determine the origin of the BE effect obtained here.

\section{Absence of long-range internal stresses}
\label{sec:NoLRstress}

\begin{figure*}[htbp]
\includegraphics[width = 1\linewidth]{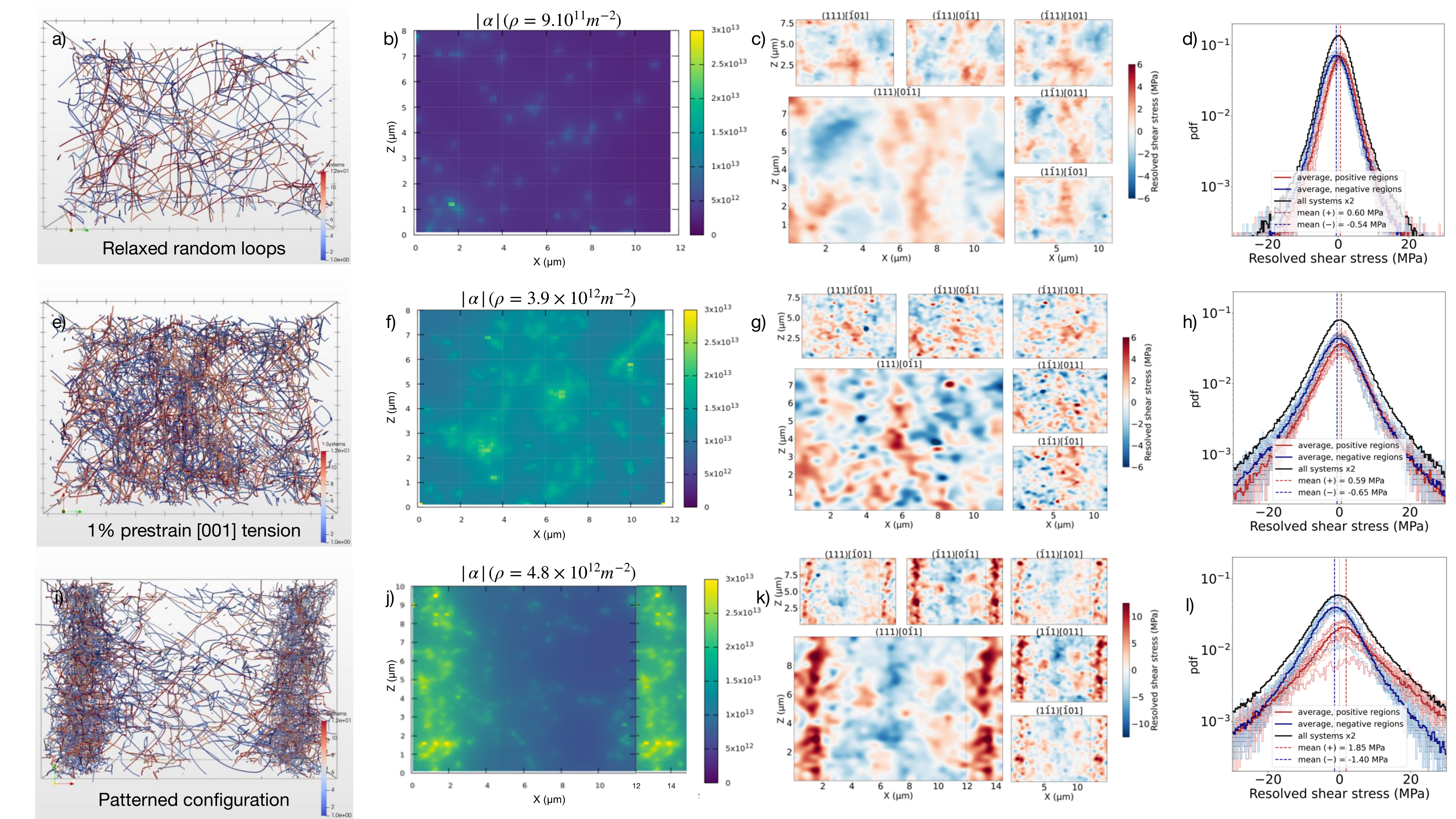}
\caption{{GND and internal stress analysis in Cu. The configurations formed b) at the end of a [001] prestrain $\gamma = 1\%$ is compared to two reference configurations: 1) a random prismatic loop distribution relaxed for 5 $\mu$s and c) a patterned configuration with dislocation cell and planar wall. b,f,j) Scalar GND density taken as $|\alpha|$ is mapped in the (010) plane passing through the center of the box with $(0.1 \mu m)^3$ voxels. c,g,k) Maps of the Gauss averaged internal stress $\Delta\tau^s=\tau_{int}^s-\tau_{app}$ for six of the height active slip systems. d,h,l) Histograms of the raw internal stress for each slip system $\Delta\tau^s$ separated into regions of uniform average stress $<\Delta\tau^s>$ from previous column of figures to highlight the polarization of the internal stress when present. Global and average curves are also provided. Histograms are consistent with Student’s t distributions.}}
\label{fig:nolris}
\end{figure*}

According to the composite model \cite{Asaro:1975eu, Mughrabi:88, Argon:2008}, long-range internal stresses (LRIS), often called backstresses, are considered the main origin of the Bauschinger effect (BE) and, more generally, of hysteresis in cyclic deformation. Measuring LRIS experimentally is challenging and possible with only a few techniques, such as X-ray diffraction and HR-EBSD. The available measurements are often indirect or ex situ, and they are rarely tied directly to the dislocation microstructure or to specific dislocation mechanisms. Dislocation dynamics (DD) simulations can address this gap, because they give stress fields at fine spatial resolution together with the full 3D dislocation microstructure and the macroscopic flow stress. We therefore used our DD simulations to test whether LRIS are present at the end of the prestrain in a [001] simulation. 

{To this end, we mapped in figure \ref{fig:nolris} the components of the GND tensor, ${\alpha}_{ij}$ , and its determinant, $|\mathbf{\alpha}|$ together with the resolved shear stress $\tau_{int}^s$ on every slip systems 's'. We compared the maps at the end of prestrain with two reference configurations. (i) A homogeneous configuration, free of long-range stress heterogeneity, is the relaxed initial microstructure of randomly placed prismatic loops in the simulation domain. (ii) A configuration mimicking the composite model of Mughrabi \cite{Asaro:1975eu, Mughrabi:88, Argon:2008} has marked wall and cell patterns, obtained after a large plastic strain of more than 10\% in multislip condition {The details of this simulation will be reported in a forthcoming paper.} }

{At the end of the [001] prestrain, the map in Fig.\ref{fig:nolris}.f) show some GND density but whithout clear patterning, a little higher than in the homogeneous reference (max value of $2\times 10^{13}m^{-2}$ as opposed to $<1\times 10^{13}m^{-2}$). This contrasts with the high density ($>2\times 10^{13}m^{-2}$) and structure of the GND seen at the wall location of the patterned configuration in Fig.\ref{fig:nolris}.j). Because the GND tensor depends on the voxel size by construction, we repeated the comparison for voxel sizes between 10 nm and 1 $\mu$m and found that the difference between the three configurations does not change qualitatively}

{Next, we computed the resolved shear stress $\tau_{int}^s=\tau_{app}+\tau^s_{disl}$ on a $55^3$ regular grid using the methodology of \cite{aissaoui:2026}. The contribution due to dislocation elastic interactions $\tau^s_{disl}$ is obtained by summing the stress of all dislocation segments in the microstructure including those of one shell of box replicas and is determined using the non-singular continuum theory developed in \cite{Cai:2006, Arsenlis:2007, Queyreau:2014, Queyreau:2020} with a core spreading $a$ of $2|\mathbf{b}|$. Simulations were run using the same non-singular formulation. The present analysis however does not use of Fast Multipole Method, but rather relies only on explicit pairwise evaluation of the Cauchy stress, so as to avoid far-field approximations. Schmid stress are obtained from the internal stress $\sigma_{int}$ as $\mathbf{\tau_{int}^s = n^s \cdot \sigma_{int}\cdot \hat{b}^s}$.}

{To better highlight stress polarization in what follows, applied stress is substracted $\Delta\tau^s= \tau_{disl}^s=\tau_{int}^s-\tau_{app}$. In the homogeneous configuration, the maps reveal large domains of uniform $\Delta\tau^s$ sign, which likely arise from dipolar interactions associated with the prismatic loop geometry, and there is little correlation between slip systems. At the end of the prestrain of the BE experiment, the $\Delta\tau^s$ maps show smaller domains and larger extreme values, with some correlation between slip systems, suggesting weak patterning. Finally, the patterned configuration reproduces the features of Mughrabi's composite model, with a clear polarization of the internal stress coinciding with the microstructure, The stress is resistive at the dislocation wall and assists dislocation motion in the dislocation-poor regions. The maps are strongly correlated across all slip systems, except for one inactive system $(\bar{1}11))[110]$}.

{In a more quantitative picture, volume averaging gives $<\tau_{int}^s>_{vol}=\tau_{app}$ (this  will be key in understanding the microstructure polarization a bit further) and $<\Delta\tau^s>_{vol}=0$ (numerical error below 0.1 MPa) as expected for a microstructure made of closed loops in a domain with PBC conditions. The histograms in Fig. \ref{fig:nolris} of $\Delta\tau^s$ exhibit heavy tails and are consistent with a Student's t distribution \cite{aissaoui:2026}. To probe the asymmetry in these distributions, we built separate histograms for regions where the locally averaged $<\Delta\tau^s>_{(yx)}$ is positive or negative. For the patterned configuration, these histograms on subset data seem also consistent with Student's t distributions, but the subset means are clearly shifted in opposite directions, confirming the asymmetry in the global histogram. Since the sign-based split gives non-zero subset means by construction, this agreement with the homogeneous reference shows that no measurable LRIS develops during the prestrain, consistent with the low GND density.}

This conclusion is also in agreement with the absence of residual curvature in any part of the dislocation microstructures at zero stress, and in agreement with the conclusions drawn by recent X-Ray micros-diffraction experiments performed on single crystals \cite{Kassner:2009fk, Kassner:2013fk}.

\section{{Local convexity of the dislocation microstructure}}

\begin{figure*}[htbp]
\includegraphics[width = 0.95\linewidth]{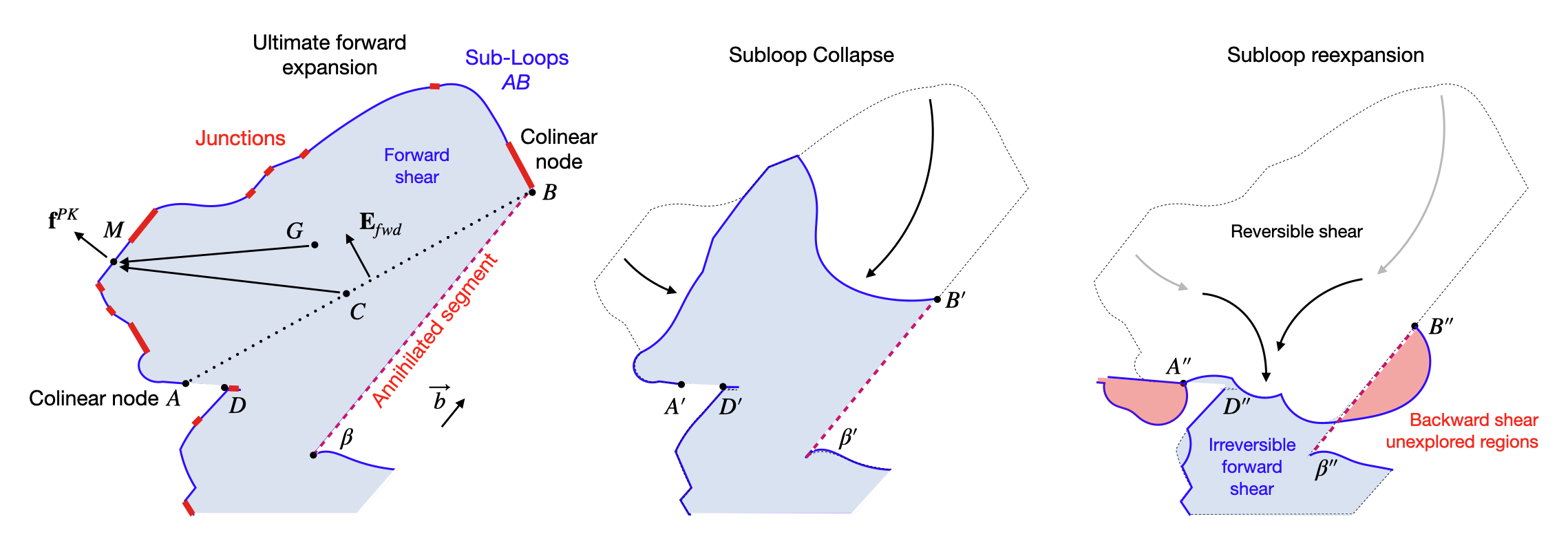}
\caption{Subloop illustration extracted from Fig. \ref{fig:1}. (a) Sketch of the ultimate dislocation configuration 4 from Fig. \ref{fig:1}.(b) during predeformation. The $A,B, D,\beta$ are primary nodes connected to colinear segments that may exit the considered thinfoil. $B$ and $\beta$ are coming from the same collinear reaction (that occurred at stage 1 from Fig. \ref{fig:1}.(b)). The microstructure is analyzed in terms of $subloops$ ending on colinear nodes, whose motion is constrained along the Burgers direction. $E_{fwd}$ is the natural expansion direction of the $imaginary$ straight segment $AB$ under forward loading, $C$ is the center of $AB$ and $M$ spans the segment. (b) Sketch of configuration 1 in Fig. \ref{fig:1}.(c), where we see that the backward motion reduces the area bounded by segment $A'B'$, and thus shortens the dislocation line length. (c) Ultimate stage and a bit beyond of Fig. \ref{fig:1}.(c).  As node $B''$ is blocked by a junction, backward motion can continue in unexplored regions and the area bounded by $A"B"$ expands.
}
\label{fig:reversible_shear}
\end{figure*}

{We first show that dislocations propagation and loop expansion are closely linked to fundamental geometric aspects, which have been mostly overlooked until now. Shear strain has to be related to the swept area by dislocation and dislocation density is to be related to the perimeter of the swept area, making these two parameters linked. This is rather obvious, when considering a closed planar loop whose expansion is driven under an applied stress. However, when we now consider realistic 3D microstructures developing during strain such as those in our DDD simulations, their evolution seems at first sight more complicated to analyze due to multiple recombination between slip systems, cross-slip events, and dislocation annihilation etc.... Dislocation loops on different slip systems are intimately intertwined. The picture becomes clearer when focusing onto dislocation segments belonging to the same plane. When doing so on the various slip planes, the microstructure is entirely made of sub loops consisting of a succession of primary segments and junctions starting and ending at collinear segments (from collinear reactions or cross-slip events for screws, see Fig. \ref{fig:reversible_shear}.a)).  We choose these collinear nodes as delimiters to what we will call $subloops$ as these nodes bound the portion of the dislocation length in the specific glide plane and height and these nodes present a constrained mobility in the $\mathbf{b}$ direction. We will show that these subloops are mostly convex and expend in an outward manner following the applied stress.}

\begin{figure*}[htbp]
\includegraphics[width = 0.99\linewidth]{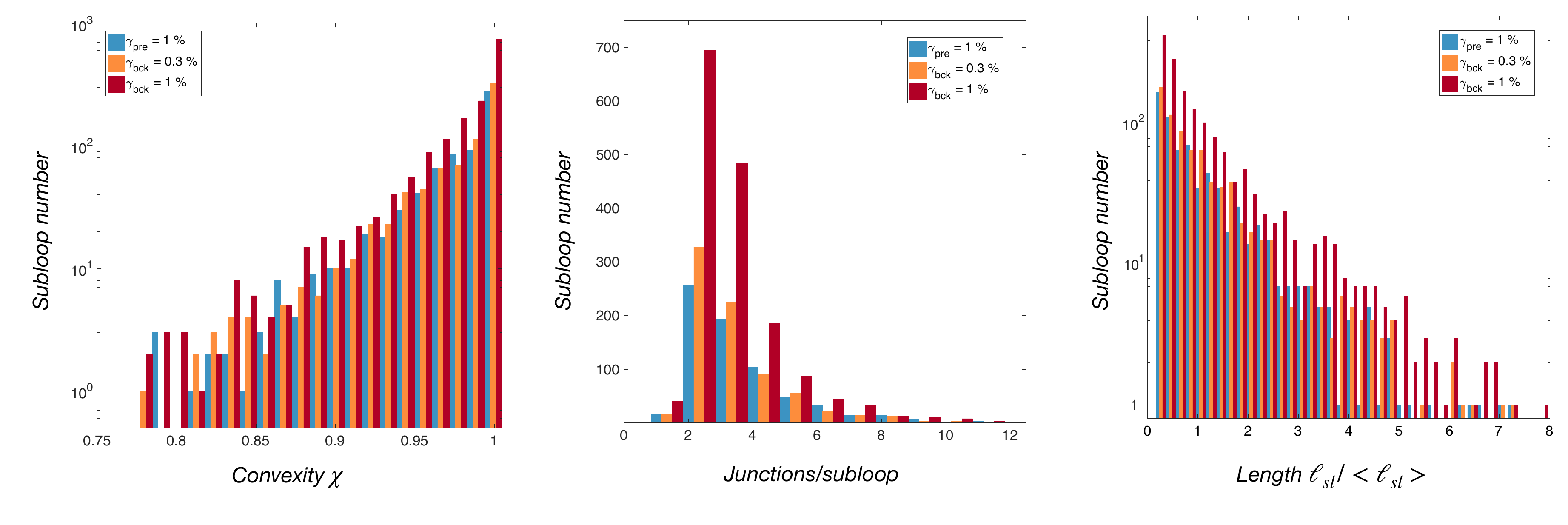}
\caption{Statistics of subloop properties for different states of the microstructure. Subloops are sub-parts of the entire dislocation microstructure that belong to a unique slip plane and start and end at collinear segments that escape the primary plane. a) Histogram of convexity $\chi$ parameters for subloops extracted from the microstructure.  $<\chi> \approx 0.97$ indicates that the subloops are mostly convex curves driven by the applied stress {see Fig. \ref{fig:expansion_subloops} in Supp. Mat.} b) and c) provide a sense of the size of subloops with b) the number of reactions (except collinear reactions) per subloops and c) histogram of the total line length of subloops. All systems are included in the analyses.
}
\label{fig:subloops}
\end{figure*}

{First, to illustrate this, we borrow a simple convexity parameter from shape analysis of 2D closed curves. This is defined as the ratio between the area enclosed by the curve and the convex hull encircling the curve, $\chi$ equals 1 for a perfectly convex shape. The fig. \ref{fig:subloops}.a) shows the histogram of $\chi$ values for the sub loops in the [001] simulation. Histograms are strongly peaked toward large values of convexity and are mostly unchanged when considering predeformation or compression, with an average value of about 0.97. We argue that dislocation subloops or closed loops remain mostly convex for two main reasons. i)  The main driving force to the segment motion is here the applied stress (see internal stress analysis fig. \ref{fig:nolris}) through the Peach and Koehler force which tends mostly to expand dislocation subloops as seen in Fig. \ref{fig:expansion_subloops} in the supplementary materials. ii) The dislocation interactions are relatively weak with a scalar interaction coefficient $\sqrt{\bar{a}}$ of about 0.3, resulting to weaker curvature when compared to the complex and at times non-convex loop geometries seen for Orowan particles as in \cite{queyreau:2010}. Additional properties of subloops will be discussed a bit further. 
}

{This novel analysis of the microstructure in terms of subloops allows to reveal the polarization of the microstructure required to understand BE and completes existing views on strain hardening and dislocation storage \cite{Kubin:2008fk}. }

\section{Identification of two elementary mechanisms}
\label{sec:Identif}

In the absence of LRIS, the BE observed in the simulations must therefore be attributed to other physical origins, {natural consequences of the local convexity of dislocation microstructure}. Evidences of these new mechanisms can be revealed by the careful observation of the backward sequence of dislocation motion in Fig.~\ref{fig:1}(c). The observation zone is the same as for the prestrain sequence in tension (Fig.~\ref{fig:1}(b)), but the dislocation behavior is now significantly different. First, junctions that were acting as strong and stable anchoring points to the dislocation microstructure are now destroyed with ease during backward motion. The first origin of the tension-compression asymmetry is thus related to the mechanical stability of junctions, which was unsuspected until now. We will see that this instability is inherited from the stress-driven curvature that mobile dislocations have before colliding with each others. The second observation has to do with the dislocation motion kinetics and the resulting dislocation density evolution. Plastic flow still occurs in strain bursts through the intermittent motion of dislocations. However, upon stress reversal, dislocations now move in the opposite -backward- direction and glide in regions of the crystal that have already been swept during the forward motion. The locked configurations of dislocations between two distinct avalanches are different as the strongest junctions -pinning points- are not located at the same positions as before and the sequence of dislocation motion is thus rather different from the one observed during the forward sequence. Backward avalanches unwind the junctions and segments stored during prestrain while forming only a few new junctions as the possible forest segments are already pinned in the microstructure. The backward motion thus leads to a significant decrease of dislocation density through unwinding of initially stored segments or direct annihilation with stored segments as it was observed in \cite{Queyreau:2009lr} for precipitation-hardened materials. A last observation is that since hard obstacles are placed at different locations due to the junction asymmetry, the backward motion will eventually explore new regions of the crystals. Only a part of the microstructure formed during prestrain is impacted by the backward motion and this is at the heart of the definition of the reversibility of plastic flow.

\begin{figure*}[htbp]
\includegraphics[width = 0.40
\linewidth]{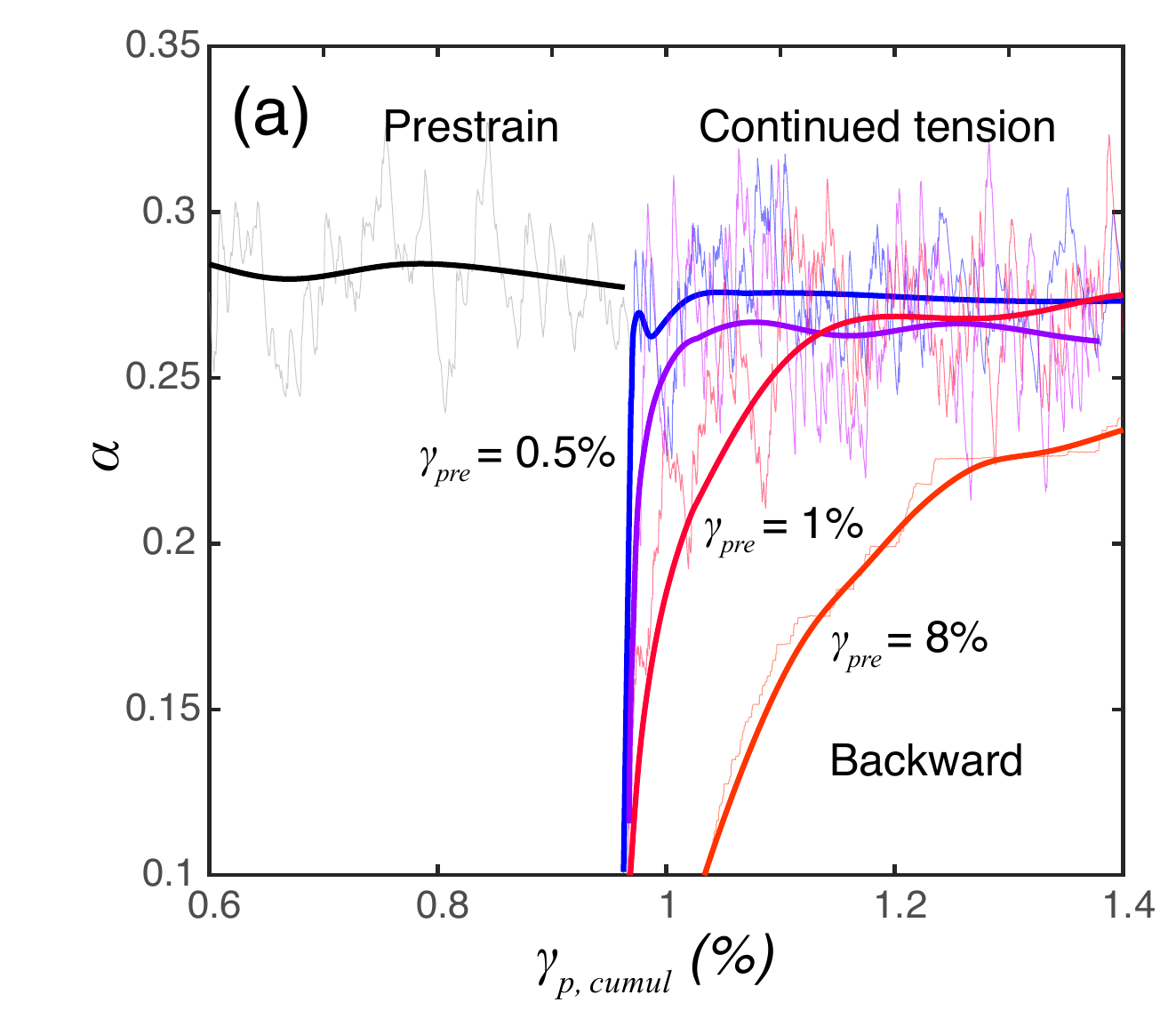}
\includegraphics[width = 0.47 \linewidth]{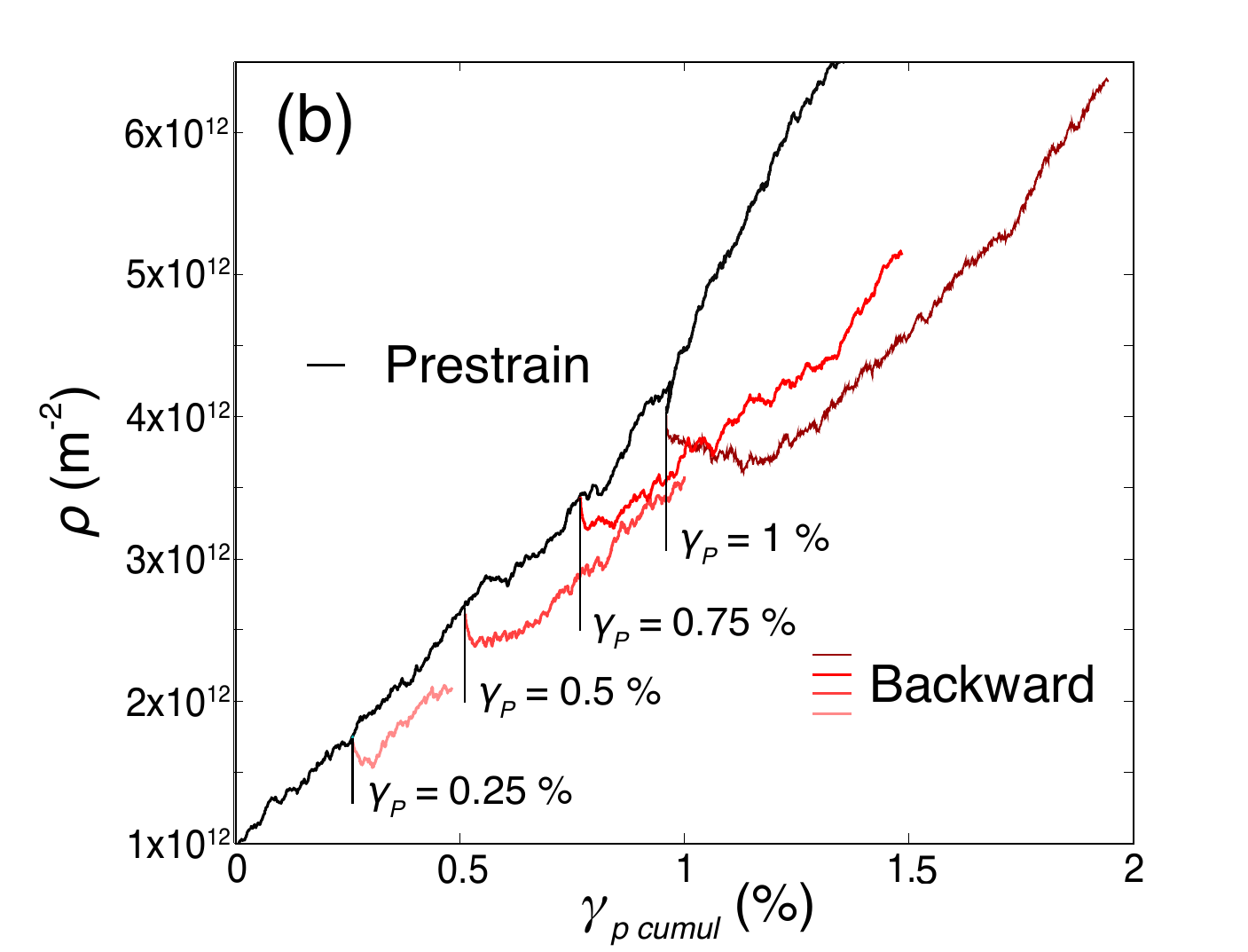}
\caption{{ Highlighting of the two original mechanisms at the origin of the tension-compression asymmetry. (a) The reduced stability of junction in the subsequent compression sequence can be seen in the lowered average interaction coefficient simply taken as $\alpha = \tau_c / \mu b \sqrt{\rho}$. Simulations are concerned with deformations along $[001]$ axis in tension or compression (backward) following various prestrains $\gamma_{pre}$. The transient on $\alpha$ is understandably small at small prestrain (i.e. $\gamma_{pre} <$ 1\%) but becomes very significant after 8\% of prestrain. The strain values have been divided by 8 for the curve corresponding to $\gamma_{pre}$ = 8\%  so that it can be displayed alongside the other curves. (b) Evolution of the total dislocation density overall slip systems for the same set of simulations. For curves corresponding to backward deformation, a large drop in density can be seen after the stress reversal and the rate of dislocation storage is reduced during a transient, the length of which increases with the amount of prestrain.}}
\label{fig:2causes}
\end{figure*}

These mostly qualitative observations are backed up by the quantitative evolution of the key parameters shown in Fig \ref{fig:2causes}. The weaker stability under compression of junctions formed in tension can be seen in the transient lowering of the interaction coefficient $\alpha = \tau_c / \mu b \sqrt{\rho}$ with $\tau_c$ the critical shear stress (cf. Fig. \ref{fig:2causes}(a))  and in the drop in the number of junctions. The reduced storage rate is clearly seen on the total dislocation density evolution (cf. Fig. \ref{fig:2causes}(b)), with a first brutal drop of density right after stress reversal, the storage rate is actually never recovered when compared with the dislocation evolution observed for continued tension. We will see later in a forthcoming paper that experimental curves showed non-linearities that suggested long ago the existence of 2 distinct mechanisms at the origin of the BE. These two effects and their duration increase with prestrain as expected. Next, we provide a finer analysis of these mechanisms. {For sake of conciseness, we will focus on [001] multislip simulation which exhibits the strongest BE and is representative of all other simulations.}

\subsection{Asymmetry of the stability of junctions formed under a stress}

\begin{figure*}[htbp]
\includegraphics[width = 0.95\linewidth]{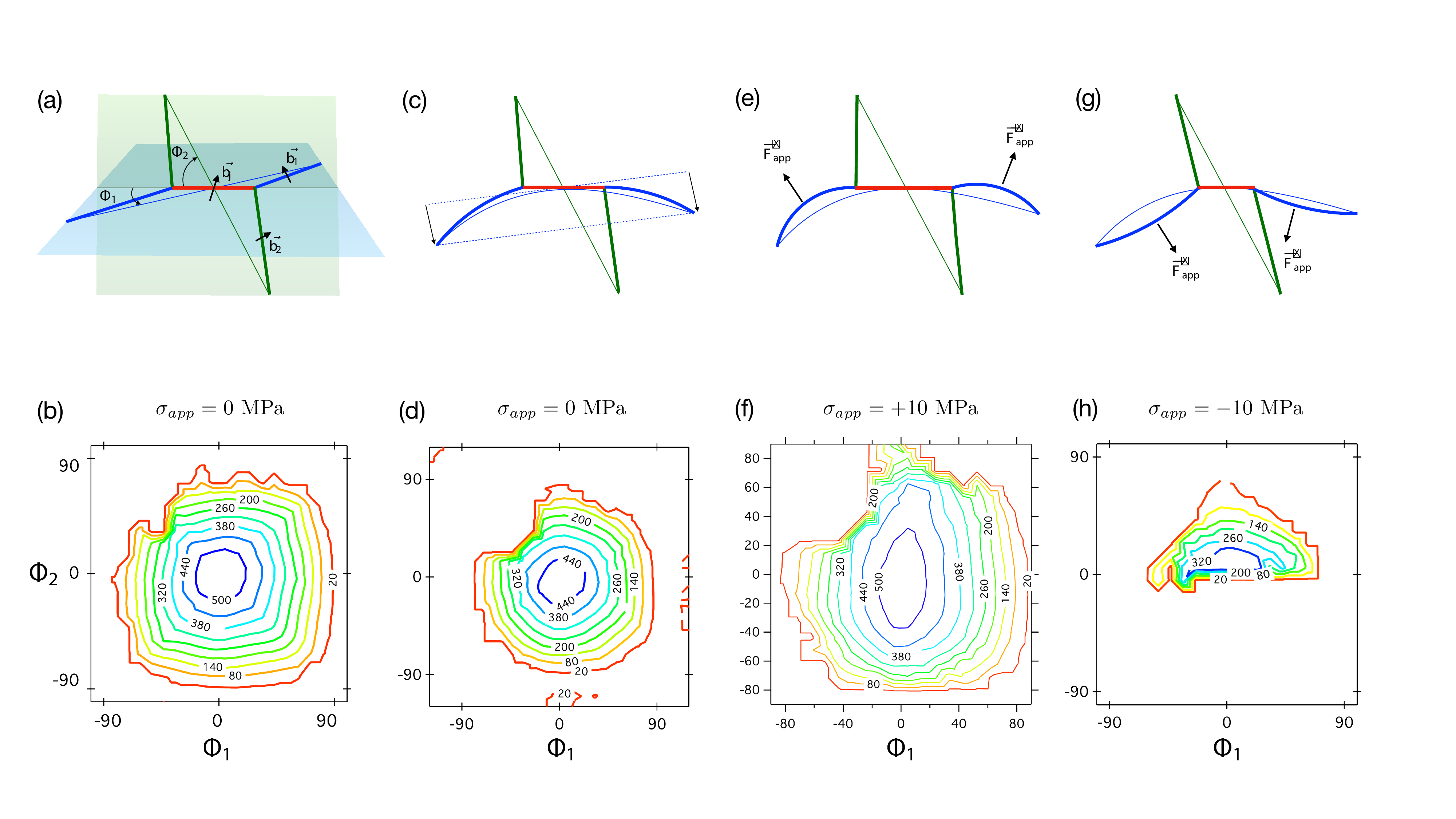}
\caption{Illustration of the stability asymmetry existing in Lomer junctions formed in extension. The various geometric configurations (a), (c), (e) and (g) used to construct a binary junction lead to different angular domains of junction stability (b), (d), (f), and (h), respectively. Configuration a is the typical picture of binary junctions formed from two straight segments forming angles $\phi_1$ and  $\phi_2$  with respect to the junction line direction. This \emph{symmetric} geometry yields a junction stability domain of almost circular shape as a function of $\phi_1$ and  $\phi_2$, that remains symmetric under stress. Outside the stability domain where junctions are formed, cross-state or repulsive configurations are found, but these are of little interest in the present discussion. To mimic configurations observed in large scale simulations, one of the dislocations is put in extension as in configuration (c). In the absence of any applied stress, the stability domain seen in (d) is virtually identical to (b). The asymmetry in the junction stability reveals itself when applying a non-zero applied stress $\sigma_{app}$. For a positive value for $\sigma_{app}$ that would correspond to a motion in the same direction as the initial extension (e), the stability domain is considerably increased and junction lengths are increased as well in (f). The angular domain of junction stability states when a junction may form, while the junction length is a good qualitative indication of its stability under stress. Finally, when applying a negative value for $\sigma_{app}$ that would correspond to the opposite backward direction to the initial extension (g), the stability domain in (h) gets much smaller and junctions are much shorter for all angles ($\phi_1$,  $\phi_2$).}
\label{fig:carto}
\end{figure*}

{A first consequence of the local convexity of subloops} is the asymmetry developing in the junction stability formed during the prestrain. To illustrate this, we investigated the stability of a single binary junction. Our choice turns toward the so-called Lomer lock as this binary reaction is one of the strongest one among junctions (just below the glissile junction), and Lomer locks may be formed among slip systems interacting with the classical loading directions considered here. For this, we revisit the methodology developed in \cite{Wickham:1999, Madec:2002, Madec:2004} where two initially straight segments are brought into collision in their middle. The initial orientation of the two segments has long been found to be one of the key parameters controlling the stability of the reaction \cite{Rodney:1999}. The various states of the reaction (unformed, formed, or a cross-state with an unzipped junction) can then be mapped as a function of the two initial orientations $\phi_1$ and  $\phi_2$ (\emph{cf.} Fig. \ref{fig:carto}(a) and (b)). In large scale simulations, {we showed that miscrostructures are locally convex} and the applied stress drive and thus 'polarize' the curvature of dislocations. To match the configurations observed in the large scale simulations one of the dislocations is in 'extension' as it is positioned at a small distance from the center of the other segment (\emph{cf.} Fig.~\ref{fig:carto}(c),(e),(g)). Figure \ref{fig:carto}(b) shows the angular domain of stability of the Lomer junction mostly centered at the origin $(0, 0)$ where the two dislocations are collinear. Another indication of the reaction stability is its length, which is also provided in the figure by isocurves with values up to 500 nm. When formed in extension, the stability domain increases in size and becomes elongated in the direction of elongation of the dislocation when a tensile stress of +10 MPa is applied (\emph{cf.} Fig.~\ref{fig:carto}(e) and (f)). This anisotropy is absent and the stability domain is smaller when no stress is applied (\emph{cf.} Fig.~\ref{fig:carto}(c) and (d)). 

The stability domain for a single Lomer lock is, however, dramatically diminished when the junction is still formed in extension but now subjected to a compressive applied stress of -10 MPa (\emph{cf.} Fig.~\ref{fig:carto}(g) and (h)). The stability domain becomes really small, still slightly extended towards the initial extension direction and junctions length are dramatically smaller leading to a reduced stability. The stability of binary junctions is thus strongly anisotropic when accounting for the natural curvature of interacting dislocations. This can be seen as a self-stress effect of the parent arms of the junction that promotes or prevents the zipping of junctions. In other words, the relative extension of dislocations affects the mechanical balance of ternary nodes, which control the zipping process. 

\begin{figure}[htbp]
\includegraphics[width = 1\linewidth]{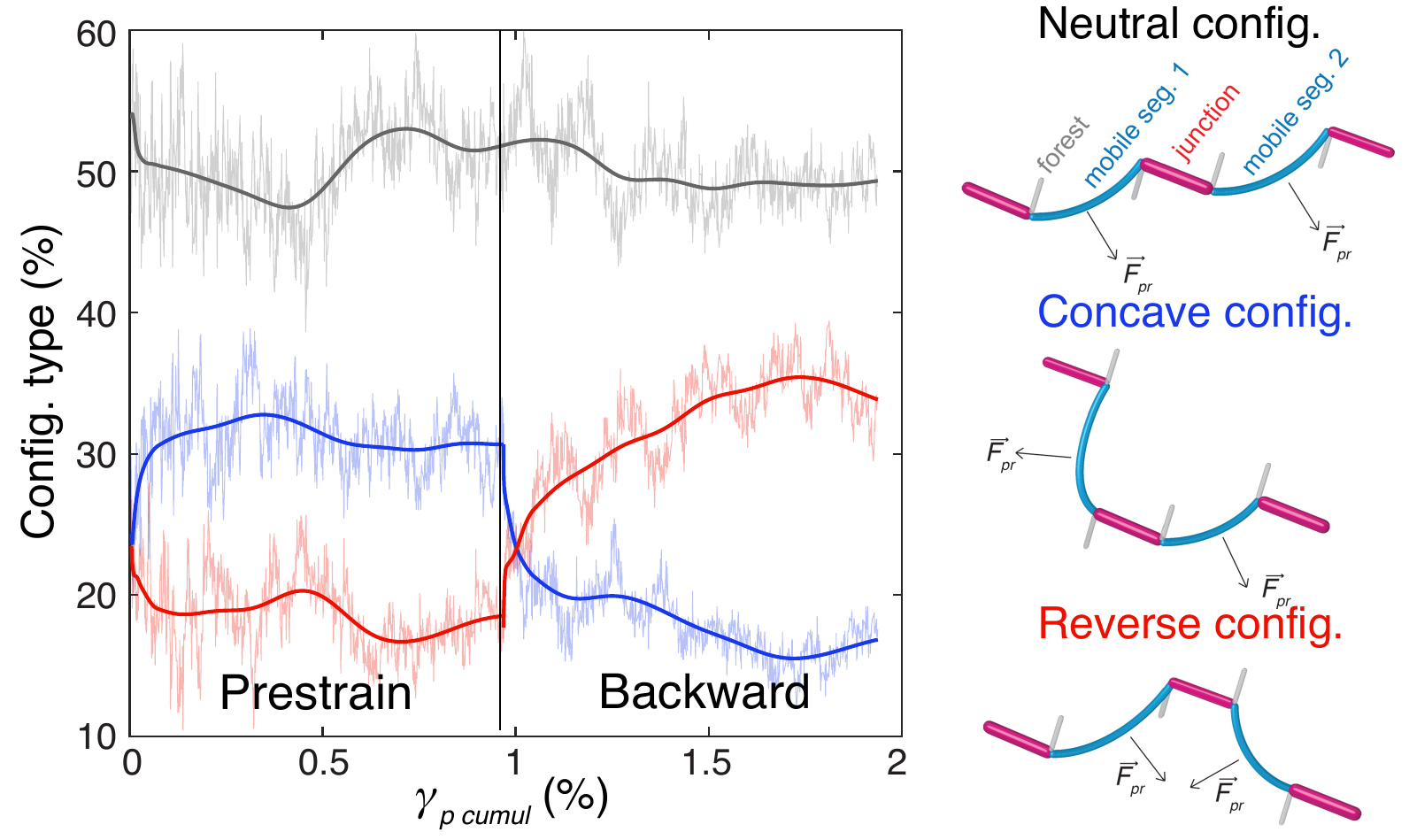}
\caption{Direct evidence of the excess of weak junctions inherited from prestrain deformation. The 3D dislocation network is analyzed in terms of ternary objects, whose schematics are shown in the right part of the figure, in the case of a $[001]$ Bauschinger test simulation. The partition of neutral, concave and convex configurations is shown as a function of deformation and accounts for about two thousand junctions. Concave configurations that are mechanically more stable are found in greater number during the prestrain, while their contribution drops during backward deformation as they are now weaker due to the asymmetry in the junction stability. Conversely, convex configurations initially weaker during prestrain, increase in number after the stress reversal as they become more stable in compression. }
\label{fig:2}
\end{figure}

While realistic microstructures encompass more varied and complex microstructures, they can still be analyzed in terms of basic configurations resembling those of the model calculations above. We now consider ternary objects made of a first parent segment connected to a junction and a second parent segment. The curvature of parent dislocations are signed with respect to the loading direction. We then distinguish three types of configurations (see sketches in Fig.~\ref{fig:2}(a)): (i) concave configurations are found when two primary segments are 'pushing' a given junction (similar to configuration Fig.~\ref{fig:carto}(e)), (ii) reverse configurations correspond to two primary segments that are both 'pulling' the connected junction (akin to configuration Fig.~\ref{fig:carto}(g))  and (iii) neutral configurations where two segments are pulling the considered junction in opposite directions (similar to configuration Fig.~\ref{fig:carto}(a)). The partition among these three configurations and its evolution with strain is shown in Fig.~\ref{fig:2}(a) for a simulation of the BE along [001] axis. These three basic configurations are sufficient to describe 100\% of the microstructure topology. Concave and convex configurations start at 25 \% each and then concave configurations take the upper hand with $\approx 32\%$ of the configurations found in the dislocation network, reverse configurations decrease to $\approx 18\%$, while neutral remain close to $\approx 50\%$. From Fig. \ref{fig:carto}, we know that concave configurations (i) are on average more stable mechanically than reverse configurations since primary segments connected to the junction promote the zipping of the junction rather than its unzipping. When loading is reversed from tension to compression, concave (i) and reverse configurations (ii) switch roles as the direction of dislocation curvature is reversed. 

An important feature of the BE is its transient nature, and this is typically poorly explained or understood by existing interpretations of the tension-compression asymmetry. But here, the explanation is rather natural. At the beginning of the compression loading, a finite pool of concave configurations for ternary objects have been inherited from the prestrain in tension. These concave configurations are unstable to different degrees in compression, to a first order approximation, this stability could be said to be proportional to the junction length. So the most unstable (short) junctions are destroyed rather early, while as the compression applied stress increases, progressively more stable (longer) junctions will be destroyed. This can be clearly seen in Fig.~\ref{fig:2}, where the number of unstable concave configuration first quickly drops from ($\approx 32\%$) then continue decreasing at a decreasing rate to stabilize at ($\approx 18\%$) of the configurations. This excess of weak junctions at stress reversal is thus the direct explanation of the lowered interaction strength observed. This transient mechanism therefore ends when most unstable configurations formed during prestrain have been destroyed or when dislocations glide in new unexplored regions of the crystals. The amount of reversibility of the plastic deformation {(see next section)} seems then to be closely related to the competition between the easy destruction of weak junctions (inherited from the prestrain) in a region already explored (reversible part) and the exploration of new regions of the crystal (unimpacted by prestrain and thus irreversible).

\subsection{{Microstructure collapse and reversible part of the plastic deformation}}

The second origin of BE found in DDD simulations is related to the reduced storage of dislocations. With the help of our novel description of the microstructure, we show that subloops collapse on themselves before re-expanding in the reverse direction.

\begin{figure*}[htbp]
\includegraphics[width = 1\linewidth]{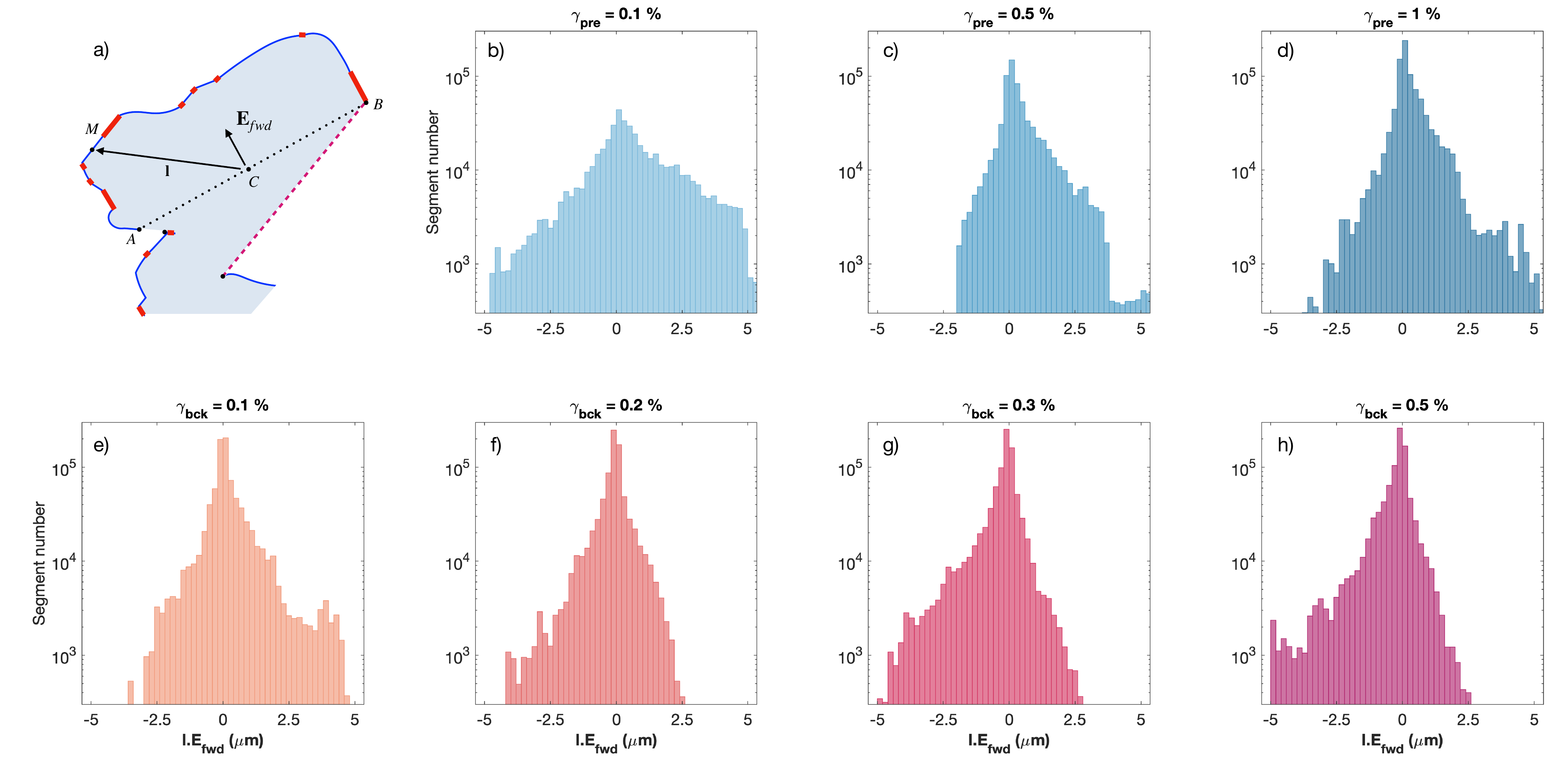}
\caption{Asymmetric expansion of subloops. a) Illustration of the expansion of dislocation subloops projected onto the natural direction of motion of segment AB delimiting the subloop. Illustration from Fig. \ref{fig:reversible_shear}. b-d) Histograms of expansion measure $m = \mathbf{l \cdot E_{fwd}} $ for subloop segments during an increasing amount of predeformation $\gamma_{pre}$. e-h) Change in histogram asymmetry induced by the subloop collapse and re-expansion in the opposite side of AB observed in compression. 
}
\label{fig:polarization_subloops}
\end{figure*}

{To explain the drop in dislocation density we need to analyze the dislocation microstructure evolution in details. While we leave the full analysis of the 3D network of dislocation for an upcoming paper, Fig. \ref{fig:subloops} gives more details regarding subloop characteristics to give a feel of what they represent. Fig. \ref{fig:subloops}.b) displays the histogram of the number of junctions found per subloop. Their number ranges from 1 to up to 12 junctions. In average, subloops are typically made of an average of $n_{jct}$ = 3.6 junctions/subloops and thus 4 to 6 primary segments.  Finally, Fig. \ref{fig:subloops}.c) shows the histogram of subloop length $l_{sl}$ for different deformation states. A given subloop length is simply $l_{sl} = \sum_{jct} l_{jct} + \sum_p l_{p}$ with $l_{p}$ and $l_{jct}$, the primary and junction lengths constituting the subloop, respectively. Here, $l_{p}$ follows a 1D Poisson distribution typical of networks as in \cite{Sills:2018} and Poisson process. $l_{jct}$ follows a distribution that resembles a gamma distribution. Interestingly, $l_{sl}$ seems to follow a 1D Poisson distribution as well. The average quantities are well defined : $<l_p>= k_0/\sqrt{\bar{a} \rho}$ and $<l_{jct}> = \kappa <l_p>$ as in \cite{Kubin:2008fk}. The figure also shows that the distributions and length scalings remain virtually unchanged after strain reversal.}

{The dislocation storage is related to the accumulation of lengths $l_p$ and $l_{jct}$. In our novel representation of the microstructure, $l_p$ and $l_{jct}$ lengths are organized in locally convex subloops. Next, we show that the subloops expansion is asymmetrical. To quantify and provide a statistical picture of the subloop expansion, we propose an extension measure as: $m = \mathbf{l} \cdot \mathbf{E}_{fwd}$ with $\mathbf{l} = \mathbf{CM}$ a vector spanning the segments and the unit vector $\mathbf{E}_{fwd}$ corresponding to the natural loop expansion direction in forward
. Fig. \ref{fig:polarization_subloops} shows the evolution of histograms for $m$ during forward deformation. The initial microstructure is symmetrical as we start with randomly oriented prismatic loops. As expected, histograms become rapidly biased towards positive values, meaning that the loops are mostly expanding the plastified region in the forward direction, and this polarization increases with deformation.  Due to directional zipping of junctions, or the pinning and trailing by collinear segments, some segments do not expand in the forward direction, which explains the large variety of values found for $m$. The distributions and resulting averages are however overwhelmingly polarized toward the forward direction.
}

\subsection{Collinear annihilation controls the reversible part of plastic flow}

{The asymmetry in histograms of $m$ progressively changes during backward deformation. In Fig.\ref{fig:polarization_subloops}.e and f), histograms become narrower (reduced dislocation density) and the contribution associated to positive values of $m$ decreases as the loops collapse on themselves. Around $\gamma_{bck} \approx \gamma_{pre}/3$, the average $<m>$ changes sign, and the loops now progressively expands with the opposite curvature. Due to the constrained mobility of the collinear nodes and the fact that the main driving force to the dislocation motion is the external load, dislocations necessarily glide in the opposite direction and within the already swept area. The mechanism is sketched in Fig. \ref{fig:reversible_shear}.b-c). The area encircled by dislocations therefore diminishes (see Fig. \ref{fig:area_subloops} in Supp. Mat.) and the perimeter (linked to dislocation density) is reduced as well. For strains larger than $\gamma_{bck} > \gamma_{pre}/2$, curvature is now reversed for most segments, and this coincides with the restarting of dislocation storage to its nominal value. The encircled region starts re-increasing by expanding into unseen crystal regions. The definition of the reversible/irreversible parts of plastic deformation becomes now evident from the Fig. \ref{fig:reversible_shear}. The collinear interactions and cross-slip play a key role in the reversible nature of plasticity, as they are the only mechanisms providing openings in the existing microstructure by which the dislocations may exit the already swept area when moving in the opposite direction. The detailed analysis of the plastified regions and shape analysis of the dislocation microstructure is left for an upcoming paper.}

The dislocation storage rate is commonly associated with the dislocation Mean Free Path (MFP) $L^i$, which captures the average distance covered by mobile dislocations before their temporary or permanent immobilisation. In \cite{Devincre:2008lr}, the dislocation MFP was decomposed into three separate terms at the origin of the storage of a dislocation segment: (i) $p_0$ the probability to form a stable junction on a mobile dislocation when crossing other dislocations. Its value was found to be equal to $0.1 \pm 0.02$; (ii) the average length of stored dislocations $<l>$ induced by the pinning by the junction whose value is classically related to the dislocation density $\rho$ as $k_0/\sqrt{\bar{a} \rho}$ with $k_0 = 1.08 \pm 0.005$ , (iii) the average length of dislocation stored in the shape of junction $l_j$ that relates to the previous quantity as $<l_j> = \kappa <l>$ with $\kappa = 0.29 \pm 0.015$. From  geometrical arguments, it was shown that the MFP of system 'i' can be expressed in the case of symmetric slip system activity as:

\begin{equation}
L^i = \frac{\mu b^2}{\tau_c^i} \left[ \frac{\sqrt{\bar{a}} n (1 + \kappa)^{3/2}}{p_0 k_0 ( n - 1 - \kappa )} \right]
\label{eq:MFP}
\end{equation}

where $n$ is the number of activated slip systems. $\bar{a}$ is a coefficient accounting for the average slip system interaction strength $<a_{ij}>$ with other systems 'j', and will depend upon the loading axis. DDD analyses confirmed this MFP decomposition by showing that $p_0$, $\kappa$ and $k_0$ were found to be constant for various loading conditions and deformation amounts. The resulting MFP values allowed to reproduce at the macroscale with a crystal plasticity model, realistic deformation curves for fcc single-crystals and monotonic loadings. 

In the present BE simulations, the observed reduced storage of Fig.~\ref{fig:2causes}(b) means that dislocations cover a longer distance before being stored, which thus is consistent with an increase of the MFP. Since the sequence in Fig.~\ref{fig:1}(c) shows that the storage of dislocations is still controlled by the immobilization induced by junctions in the wake of plastic bursts, the decomposition of the MFP according to Eq .~\ref{eq:MFP} based on geometrical arguments is still relevant to the case of the reversed deformation. In \cite{Devincre:2008lr}, a statistical analysis was proposed to measure the dimensionless coefficients $p_0$, $\kappa$ and $k_0$ from DDD simulations. However, since simulations were carried under monotonic loading conditions, the analysis relied upon the integration of the dislocation density variations. Due to the transient nature of the BE, we developed a new analysis strategy based on the instantaneous density evolution to capture possible evolution of $p_0$, in particular. An obvious drawback of using instantaneous density evolution is that it yields large fluctuations of the measured parameters. Nonetheless, the analysis made on the prestrain section of the BE simulations are very well in line with results obtained in \cite{Devincre:2008lr}.

\begin{figure*}[htbp]
\includegraphics[width = 0.32\linewidth]{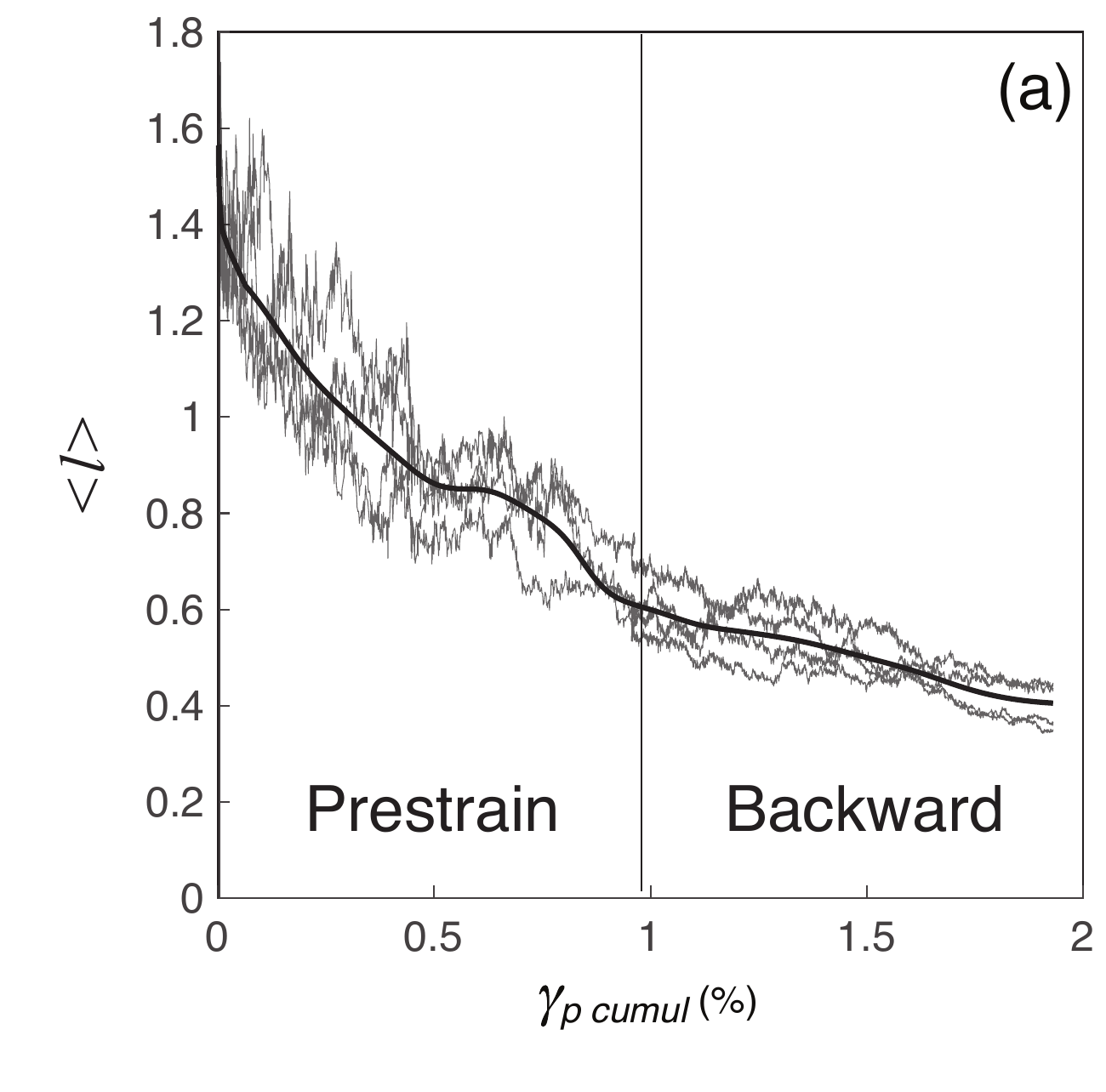}
\includegraphics[width = 0.32\linewidth]{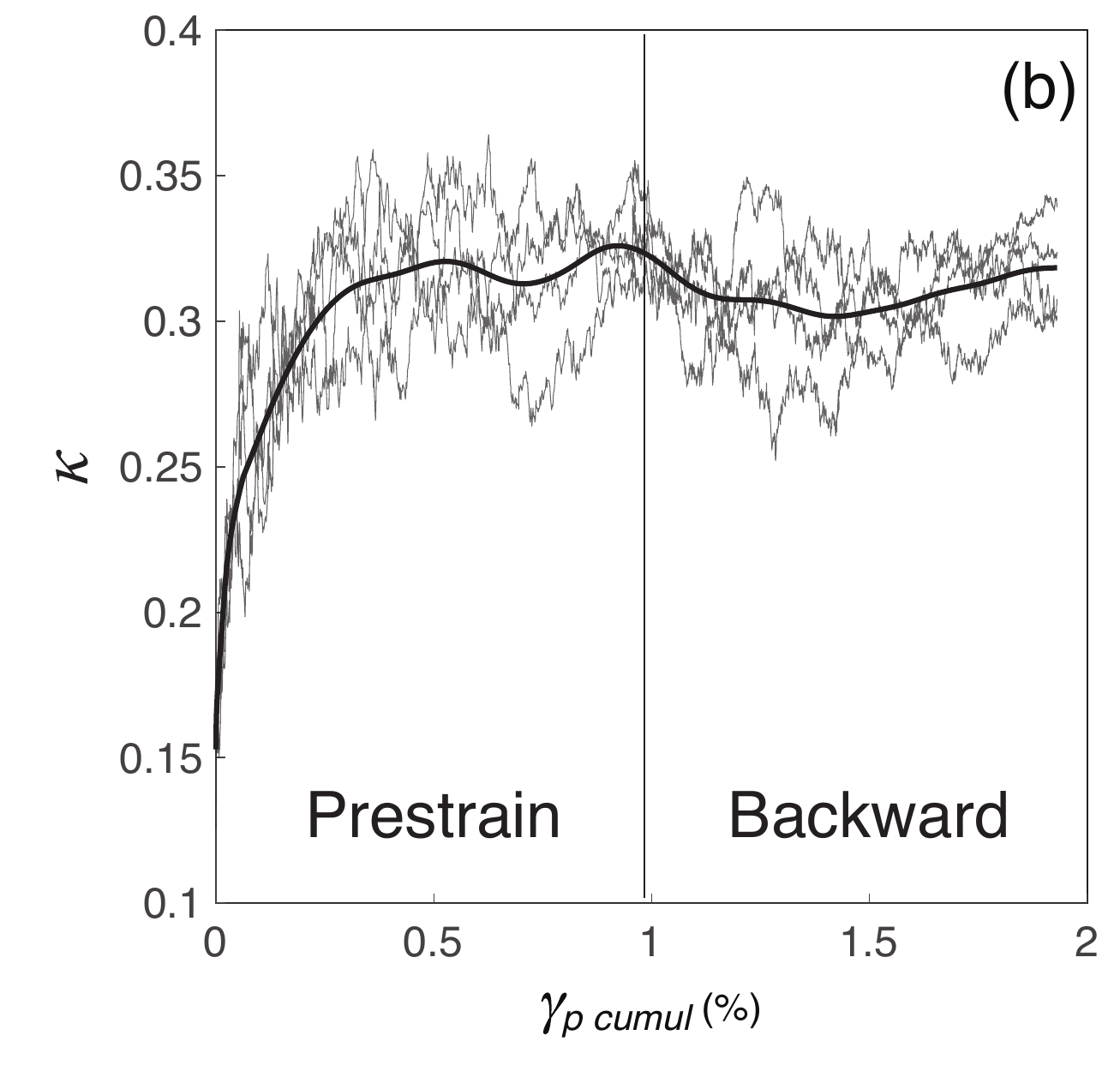}
\includegraphics[width = 0.32\linewidth]{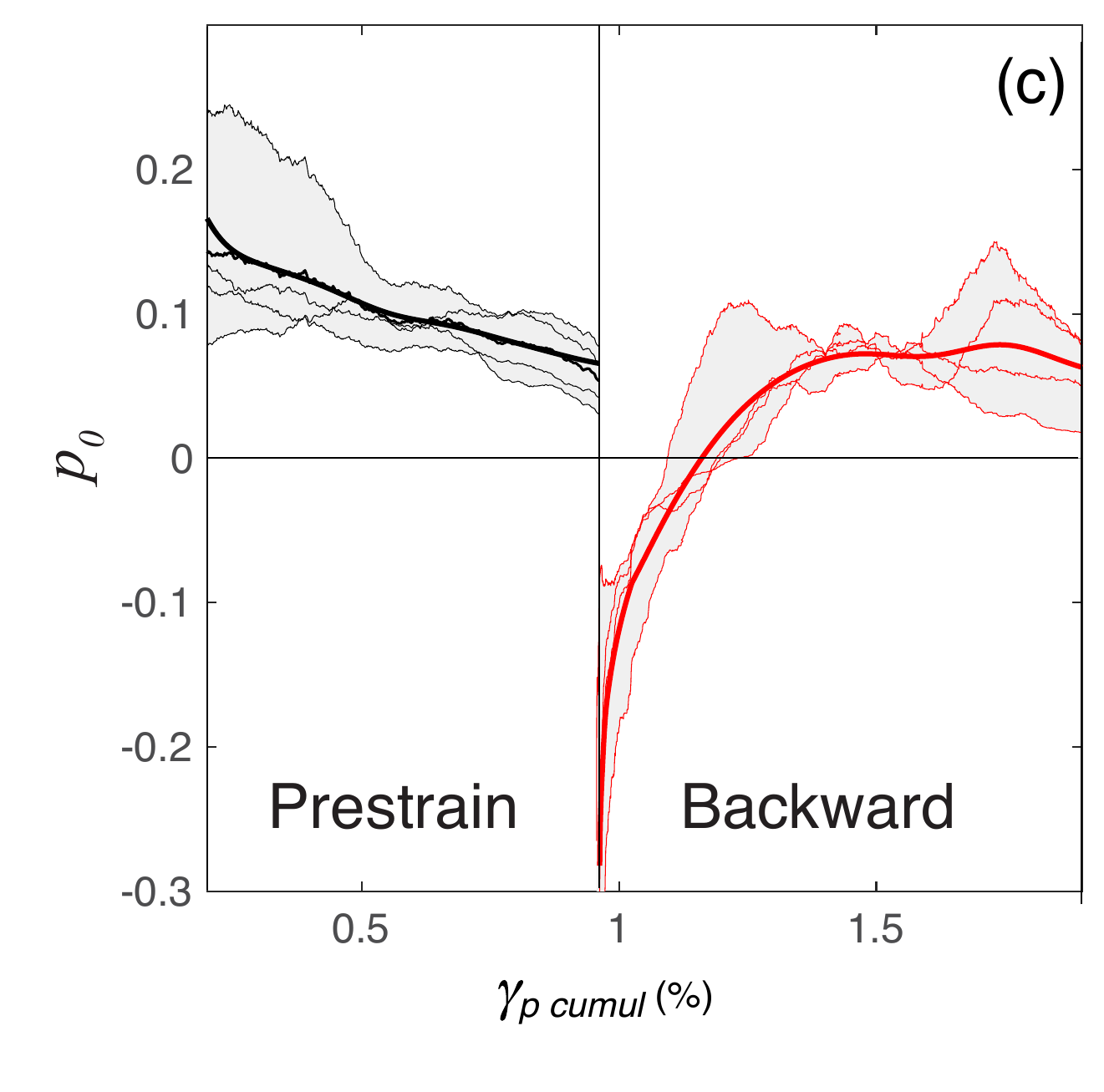}
\caption{Statistical analysis of the three physical ingredients impacting the MFP of dislocations \cite{Devincre:2008lr}. The simulations are concerned once more with the BE experiment along [001]. Gauss kernel averages (thick curves) of these parameters are shown alongside the calculations on a per system basis (thin lines), to give an appreciation of the variability of these parameters. (a) Evolution of the average primary length $<l>$ in $\mu$m as a function of strain. (b) Evolution of the ratio of junction length defined as $\kappa = <l_j> / <l>$ with $<l_j>$ the average junction length. The expected value from monotonous loading is $\kappa = \kappa_0 / (1+\kappa_0) \approx 0.29 \pm 0.015$. Curves in (a) and (b) do not show any major modifications at the stress reversal and onwards, the scaling of $<l>$ and $<l_j>$ with $1/ \sqrt{\rho}$ is preserved. A small decrease of $<l>$ and $<l_j>$ is certainly present as $\rho$ decreases after stress reversal. (c) Analysis of the rate of formation of junctions $p_0$ per unit of deformation as a function of the deformation. After stress reversal, $p_0$ starts back to negative values and slowly goes back to its prestrain value. The expected value from monotonic calculation is $p_0 = 0.1 \pm 0.02$.}
\label{fig:MFP}
\end{figure*}

An example of the results of such an analysis is displayed in Fig. \ref{fig:MFP}. Surprizingly, the average segment length $<l>$ and $<l_j>$ remain both mostly unchanged by the stress reversal, and their values scale simply with dislocation density as $\rho^{-1/2}$. $<l>$ and $<l_j>$ then, continue to follow the similarity principle in non monotonic loadings. On the contrary, the rate $p_0$ of formation of junctions is significantly altered after loading reversal. During, backward deformation, $p_0$ starts from negative values then slowly goes up to positive rates for a backward deformation of about ${0.5\times\gamma_{pre}}$ and only reaches its forward value after a deformation close to the amount of prestrain deformation. This effect appears to be much stronger than the previous effect on junction stability.

The transient associated with this second effect is clearly seen on fig. \ref{fig:MFP}(c). Its mechanistic explanation can be stated as follows. Segments that were stored the last are easily unstored by the backward motion of the mobile dislocation with almost no new junction formation after the stress reversal. The strongest among the junction may remain in the beginning, but the easy backward motion of mobile segment lead to arm configurations for which junctions are not stable anymore, and the primary loop collapses on itself. As backward deformation proceeds, segments on other slip systems will lead to the formation of new pinning points in different locations, helping the dislocation to propagate and store line length in new unexplored regions of the crystal.

It must be emphasized that the present mechanism associated with dislocation MFP is different from the previous mechanism regarding the stability of junctions. When considering equation ~\ref{eq:MFP}, it is however true that the MFP of dislocations is impacted by both the average strength of reactions $\bar{a}$ and the rate of junctions leading to dislocation storage $p_0$. However, these two effects are clearly separated and $p_0$ was found to be constant for the common loading directions associated to multislip and thus various interaction strengths. Indeed, the junction strength controls the initiation of a critical event (plastic burst or avalanche), while $p_0$ described the number of collisions before finding one that will ultimately stop the avalanche. As will be shown in a forthcoming paper, the impact of the lowered $p_0$ is a much stronger effect than the lowered junctions stability, and its effect is felt long after. The reduced strength of junctions inherited from the prestrain could never explain alone the decrease in dislocation density, as a reduced $\alpha$ can at most lead to an absence of storage.

\section*{Conclusions}

In this work, we have proposed a comprehensive set of realistic DDD simulations of the Bauschinger experiments in single crystals of fcc metals, whose deformation is entirely controlled by dislocation-dislocation interactions. The large BE observed here is in agreement with what is observed experimentally. We proposed a detailed and precise analysis of the internal stresses felt by dislocations, through the careful analysis of GND and internal stress mapping and quantification, in comparison with well defined configurations. This analysis rules out the presence of backstresses in single crystals as a possible explanation of the BE observed for the small prestrain considered here. Instead, we propose a novel decomposition of the complex 3D microstructure in terms of subloops segments topologically belonging to a single slip plane. In absence of Peierls stress, subloop propagation is ascribed to collinear nodes with constrained mobility. We demonstrated that the polarization required for the hysteresis is thus associated to the dislocation microstructure itself as subloops are locally convex and the applied stress and junction stability favor a forward curvature (while backward arrangement are still possible but statistically less probable).
we identified two original consequences of this microstructure polarization, that constitute the elementary mechanisms for the BE in the shape of an excess of weak junctions due to an asymmetry in the junction stability formed under a signed applied stress, and a reduced dislocation storage due to the unwinding of stored segments, and loop collapses as the subloop change of polarization. These two mechanisms provide a clear and direct explanation of the BE, and allow for an unambiguous explanation of the transient and reversibility aspects of the BE. Finally, we also observed that dislocations can explored new regions of the crystals in backward motion by escaping through collinear annihilated segments. This constitutes one of the rare opening of microstructure for a dislocation while remaining in its original glide plane.

\section*{Supplementary Materials}

\subsection*{Additional subloop Analysis}

\begin{figure*}[htbp]
\includegraphics[width = 1\linewidth]{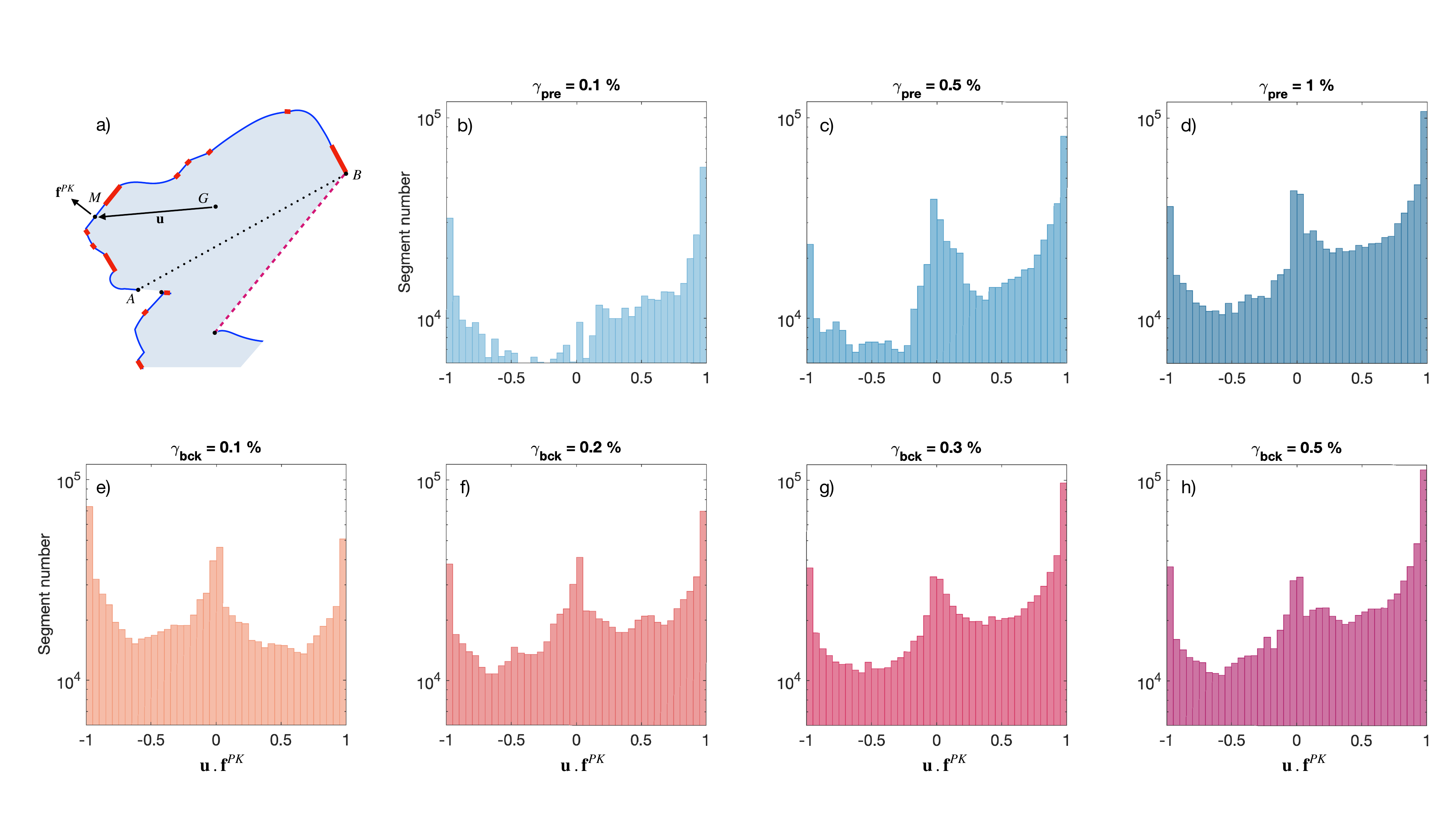}
\caption{Illustration that the applied stress mostly expands the subloops in an outward fashion. For this, a) the local Peach and Koehler force $\mathbf{f}^{PK}$ resulting from the applied stress is projected onto the unit vector $\mathbf{u}$.  Histograms obtained for different states of the microstructure during predeformation b-c) and in compression e-h). }
\label{fig:expansion_subloops}
\end{figure*}

{First, we show that the applied stress through the Peach and Koehler force $\mathbf{f}^{PK}$ causes the sub-loops to expand outwards. Subloops are delimitated by collinear segments i.e. nodes A and B in Fig. \ref{fig:expansion_subloops} (see also main text). Let's call $\mathbf{G}$ the centroid of the area defined by the dislocation line and the $virtual$ segment $AB$. $\mathbf{G}$ will act as a good reference center to track loop expansion. We asses the expansion of subloops by the scalar product of $\mathbf{f}^{PK}$ and expansion vector $\mathbf{u}$ between $\mathbf{G}$ and $\mathbf{M}$, spanning the dislocation subloop. Figure \ref{fig:expansion_subloops} shows the histogram and the evolution with deformation of this scalar product after normalization. During prestrain in tension, the histograms Fig. \ref{fig:expansion_subloops}.b-d) are clearly asymmetrical with maxima at +1, corresponding to subloop expansion and a smaller peak for $\mathbf{f}^{PK} \cdot \mathbf{u} = 0$ progressively developing. Interestingly, this latter peak is mostly due to junction segments. Other values of this scalar may be found and are associated to the various configurations found in the microstructure.}

{When considering histograms during backward deformation, $\mathbf{f}^{PK}$ changes sign. We see first that the asymmetry in the histograms are reverted in fig. \ref{fig:expansion_subloops}.e) an .f)  while preserving the prominent features of forward histograms. This means that $\mathbf{f}^{PK}$ tend to reduce the size of subloops that are still expanded in the forward side. Eventually, the loops will expand in the backward side, the centroid G will be on the other side of segment AB in agreement with Fig. \ref{fig:polarization_subloops} in the main text, and the $\mathbf{f}^{PK}$ will revert to expand the subloops in the backward side corresponding to histograms fig. \ref{fig:expansion_subloops}.g) and .h).}

\begin{figure*}[htbp]
\includegraphics[width = 1\linewidth]{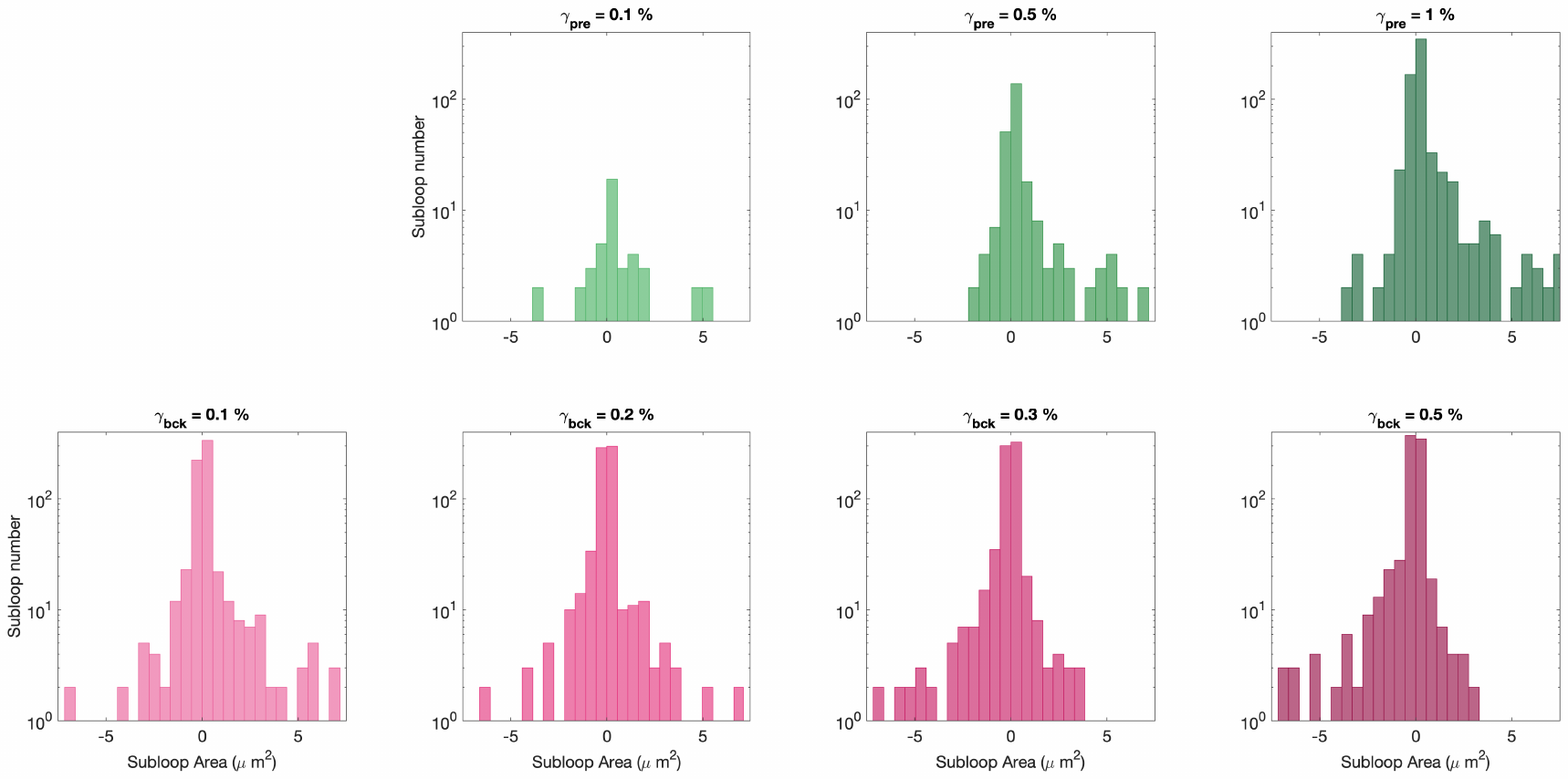}
\caption{Polarization of Subloop area. Areas are signed with respect to the expansion direction in the forward direction, taken as a fixed reference. Top row, evolution of histograms of subloops areas as function of predeformation. Bottom row, evolution of the histograms during the subsequent backward deformation. In agreement with Fig. \ref{fig:polarization_subloops} and \ref{fig:expansion_subloops}, histograms are asymmetric as subloops expansion is controlled by the sign of the applied stress. 
}
\label{fig:area_subloops}
\end{figure*}

{Conversely, the asymmetry of the microstructure can be revealed through the expansion area of subloops. Area encircled by the subloops may be signed wether they expand or decrease the already sheared region in tension. This analysis is shown in Fig. \ref{fig:area_subloops} where histograms presents the signed area captured by subloops for different strain states. Once again, histograms become polarized towards positive areas as predeformation progresses along with an increase in the subloop number. After strain reversal, histograms progressively change of polarization in agreement with Fig. \ref{fig:polarization_subloops}. }

{}

\bibliography{micro_polarization.bib}

\end{document}